\documentclass[a4paper,11pt]{article}
\usepackage{amsmath}
\usepackage{amssymb}
\usepackage{epsfig}
\usepackage{graphicx}
\usepackage[numbers,sort&compress]{natbib}
\usepackage{color}
\usepackage[colorlinks=true
,urlcolor=blue
,anchorcolor=blue
,citecolor=blue
,filecolor=blue
,linkcolor=blue
,menucolor=blue
,pagecolor=blue
,linktocpage=true
,pdfproducer=medialab
,pdfa=true
]{hyperref}
\makeatletter
\gdef\@fpheader{Prepared for submission to JHEP}
\gdef\@journal{jhep}

\newif\ifnotoc\notocfalse
\newif\ifemailadd\emailaddfalse
\newif\iftoccontinuous\toccontinuousfalse

\def\@subheader{\@empty}
\def\@keywords{\@empty}
\def\@abstract{\@empty}
\def\@xtum{\@empty}
\def\@dedicated{\@empty}
\def\@arxivnumber{\@empty}
\def\@collaboration{\@empty}
\def\@collaborationImg{\@empty}
\def\@proceeding{\@empty}
\def\@preprint{\@empty}
\newcommand{\subheader}[1]{\gdef\@subheader{#1}}
\newcommand{\keywords}[1]{\if!\@keywords!\gdef\@keywords{#1}\else%
\PackageWarningNoLine{\jname}{Keywords already defined.\MessageBreak Ignoring last definition.}\fi}
\renewcommand{\abstract}[1]{\gdef\@abstract{#1}}
\newcommand{\dedicated}[1]{\gdef\@dedicated{#1}}
\newcommand{\arxivnumber}[1]{\gdef\@arxivnumber{#1}}
\newcommand{\proceeding}[1]{\gdef\@proceeding{#1}}
\newcommand{\xtumfont}[1]{\textsc{#1}}
\newcommand{\correctionref}[3]{\gdef\@xtum{\xtumfont{#1} \href{#2}{#3}}}
\newcommand\jname{JHEP}
\newcommand\acknowledgments{\section*{Acknowledgments}}

\newcommand\preprint[1]{\gdef\@preprint{\hfill #1}}
\newcommand\note[2][]{%
\if!#1!%
\stepcounter{footnote}\footnotetext{#2}%
\else%
{\renewcommand\thefootnote{#1}\footnotetext{#2}}%
\fi}

\newtoks\auth@toks
\renewcommand{\author}[2][]{%
  \if!#1!%
    \auth@toks=\expandafter{\the\auth@toks#2\ }%
  \else
    \auth@toks=\expandafter{\the\auth@toks#2$^{#1}$\ }%
  \fi
}
\newtoks\affil@toks\newif\ifaffil\affilfalse
\newcommand{\affiliation}[2][]{%
\affiltrue
  \if!#1!%
    \affil@toks=\expandafter{\the\affil@toks{\item[]#2}}%
  \else
    \affil@toks=\expandafter{\the\affil@toks{\item[$^{#1}$]#2}}%
  \fi
}
\newtoks\email@toks\newcounter{email@counter}%
\newcommand{\emailAdd}[1]{%
\emailaddtrue%
\ifnum\theemail@counter>0\email@toks=\expandafter{\the\email@toks, \@email{#1}}%
\else\email@toks=\expandafter{\the\email@toks\@email{#1}}%
\fi\stepcounter{email@counter}}
\newcommand{\@email}[1]{\href{mailto:#1}{\tt #1}}

\newcommand*\collaboration[1]{\gdef\@collaboration{#1}}
\newcommand*\collaborationImg[2][]{\gdef\@collaborationImg{#2}}
\newcommand\afterLogoSpace{\smallskip}
\newcommand\afterSubheaderSpace{\vskip3pt plus 2pt minus 1pt}
\newcommand\afterProceedingsSpace{\vskip21pt plus0.4fil minus15pt}
\newcommand\afterTitleSpace{\vskip23pt plus0.06fil minus13pt}
\newcommand\afterRuleSpace{\vskip23pt plus0.06fil minus13pt}
\newcommand\afterCollaborationSpace{\vskip3pt plus 2pt minus 1pt}
\newcommand\afterCollaborationImgSpace{\vskip3pt plus 2pt minus 1pt}
\newcommand\afterAuthorSpace{\vskip5pt plus4pt minus4pt}
\newcommand\afterAffiliationSpace{\vskip3pt plus3pt}
\newcommand\afterEmailSpace{\vskip16pt plus9pt minus10pt\filbreak}
\newcommand\afterXtumSpace{\par\bigskip}
\newcommand\afterAbstractSpace{\vskip16pt plus9pt minus13pt}
\newcommand\afterKeywordsSpace{\vskip16pt plus9pt minus13pt}
\newcommand\afterArxivSpace{\vskip3pt plus0.01fil minus10pt}
\newcommand\afterDedicatedSpace{\vskip0pt plus0.01fil}
\newcommand\afterTocSpace{\bigskip\medskip}
\newcommand\afterTocRuleSpace{\bigskip\bigskip}
\newlength{\affiliationsSep}
\newcommand\beforetochook{\pagestyle{myplain}\pagenumbering{roman}}
\DeclareFixedFont\trfont{OT1}{phv}{b}{sc}{11}
\renewcommand\maketitle{
\pagestyle{empty}
\thispagestyle{titlepage}
\setcounter{page}{0}
\noindent{\small\scshape\@fpheader}\@preprint\par
\afterLogoSpace
\if!\@subheader!\else\noindent{\trfont{\@subheader}}\fi
\afterSubheaderSpace
\if!\@proceeding!\else\noindent{\sc\@proceeding}\fi
\afterProceedingsSpace
{\LARGE\flushleft\sffamily\bfseries\@title\par}
\afterTitleSpace
\hrule height 1.5\p@%
\afterRuleSpace
\if!\@collaboration!\else
{\Large\bfseries\sffamily\raggedright\@collaboration}\par
\afterCollaborationSpace
\fi
\if!\@collaborationImg!\else
{\normalsize\bfseries\sffamily\raggedright\@collaborationImg}\par
\afterCollaborationImgSpace
\fi
{\bfseries\raggedright\sffamily\the\auth@toks\par}
\afterAuthorSpace
\ifaffil\begin{list}{}{%
\setlength{\leftmargin}{0.28cm}%
\setlength{\labelsep}{0pt}%
\setlength{\itemsep}{\affiliationsSep}%
\setlength{\topsep}{-\parskip}}
\itshape\small%
\the\affil@toks
\end{list}\fi
\afterAffiliationSpace
\ifemailadd 
\noindent\hspace{0.28cm}\begin{minipage}[l]{.9\textwidth}
\begin{flushleft}
\textit{E-mail:} \the\email@toks
\end{flushleft}
\end{minipage}
\else 
\PackageWarningNoLine{\jname}{E-mails are missing.\MessageBreak Plese use \protect\emailAdd\space macro to provide e-mails.}
\fi
\afterEmailSpace
\if!\@xtum!\else\noindent{\@xtum}\afterXtumSpace\fi
\if!\@abstract!\else\noindent{\renewcommand\baselinestretch{.9}\textsc{Abstract:}}\ \@abstract\afterAbstractSpace\fi
\if!\@keywords!\else\noindent{\textsc{Keywords:}} \@keywords\afterKeywordsSpace\fi
\if!\@arxivnumber!\else\noindent{\textsc{ArXiv ePrint:}} \href{http://arxiv.org/abs/\@arxivnumber}{\@arxivnumber}\afterArxivSpace\fi
\if!\@dedicated!\else\vbox{\small\it\raggedleft\@dedicated}\afterDedicatedSpace\fi
\ifnotoc\else
\iftoccontinuous\else\newpage\fi
\beforetochook\hrule
\tableofcontents
\afterTocSpace
\hrule
\afterTocRuleSpace
\fi
\setcounter{footnote}{0}
\pagestyle{myplain}\pagenumbering{arabic}
} 

\renewcommand{\baselinestretch}{1.1}\normalsize
\divide\@tempdima\baselineskip
\@tempcnta=\@tempdima
\skip\@mpfootins = \skip\footins
\renewcommand{\@dotsep}{10000}
\newcommand\ps@myplain{
\pagenumbering{arabic}
\renewcommand\@oddfoot{\hfill-- \thepage\ --\hfill}
\renewcommand\@oddhead{}}
\let\ps@plain=\ps@myplain

\newcommand\ps@titlepage{\renewcommand\@oddfoot{}\renewcommand\@oddhead{}}

\numberwithin{equation}{section}

\renewcommand\section{\@startsection{section}{1}{\z@}%
                                   {-3.5ex \@plus -1.3ex \@minus -.7ex}%
                                   {2.3ex \@plus.4ex \@minus .4ex}%
                                   {\normalfont\large\bfseries}}
\renewcommand\subsection{\@startsection{subsection}{2}{\z@}%
                                   {-2.3ex\@plus -1ex \@minus -.5ex}%
                                   {1.2ex \@plus .3ex \@minus .3ex}%
                                   {\normalfont\normalsize\bfseries}}
\renewcommand\subsubsection{\@startsection{subsubsection}{3}{\z@}%
                                   {-2.3ex\@plus -1ex \@minus -.5ex}%
                                   {1ex \@plus .2ex \@minus .2ex}%
                                   {\normalfont\normalsize\bfseries}}
\renewcommand\paragraph{\@startsection{paragraph}{4}{\z@}%
                                   {1.75ex \@plus1ex \@minus.2ex}%
                                   {-1em}%
                                   {\normalfont\normalsize\bfseries}}
\renewcommand\subparagraph{\@startsection{subparagraph}{5}{\parindent}%
                                   {1.75ex \@plus1ex \@minus .2ex}%
                                   {-1em}%
                                   {\normalfont\normalsize\bfseries}}

\def\fnum@figure{\textbf{\figurename\nobreakspace\thefigure}}
\def\fnum@table{\textbf{\tablename\nobreakspace\thetable}}
\long\def\@makecaption#1#2{%
  \vskip\abovecaptionskip
  \sbox\@tempboxa{\small #1. #2}%
  \ifdim \wd\@tempboxa >\hsize
    \small #1. #2\par
  \else
    \global \@minipagefalse
    \hb@xt@\hsize{\hfil\box\@tempboxa\hfil}%
  \fi
  \vskip\belowcaptionskip}

\renewenvironment{thebibliography}[1]{%
\begin{oldthebibliography}{#1}%
\small%
\raggedright%
\setlength{\itemsep}{5pt plus 0.2ex minus 0.05ex}%
}%
{%
\end{oldthebibliography}%
}

\makeatother
\usepackage[T1]{fontenc}
\usepackage{placeins}
\usepackage{array,booktabs,tabularx}

\newcommand{\Pauli}{\mathcal P_L}
\newcommand{\Dmagic}{\widehat{\mathcal O}_{\alpha}}

\newcommand{\ket}[1]{\lvert #1\rangle}

\newcommand{\dd}{\mathrm d}

\title{Quantum Magic in Integrable Quantum Field Theories}
\author[a,b]{M.~A. Rajabpour}
\affiliation[a]{Instituto de F\'isica, Universidade Federal Fluminense,\\ Av. Gal. Milton Tavares de Souza s/n, Gragoat\'a, 24210-346 Niter\'oi, RJ, Brazil}
\affiliation[b]{Theoretical Physics III, Center for Electronic Correlations and Magnetism,\\ Institute of Physics, University of Augsburg, D-86135 Augsburg, Germany}
\abstract{Quantum magic provides a complementary perspective on the spectral structure of massive quantum field theories. We investigate the universal finite-size behaviour of the ground-state stabilizer R\'enyi entropy in the thermal and magnetic Ising field theories. Its formulation in terms of boundary partition functions reveals that static magic probes boundary spectral and scattering data, even in a homogeneous periodic system. In the free massive thermal theory, the exact crossover at $\alpha=1/2$ is monotonic, whereas perturbative resummation and independent complete Pauli sums yield closely agreeing reconstructions of a nonmonotonic crossover at $\alpha=2$. In the magnetic $E_8$ theory, an exact overlap correspondence relates the half-index stabilizer R\'enyi entropy to the fixed- and free-boundary $g$-functions. Quantitative comparisons support the identification of the fixed-boundary contribution with the known minimal integrable solution, and we obtain closely agreeing free-boundary crossover estimates from resummed microscopic expansions and direct periodic-chain overlaps. The resulting crossover exhibits a competition between bulk-particle and localized boundary contributions. Numerical evidence and integrable fusion arguments support the conjecture that its leading infrared decay is governed by a boundary excitation of energy $\epsilon_b=m_2/2=m_1\cos(\pi/5)$, below the lightest bulk mass $m_1$. Connected winding expansions and complete Pauli sums further motivate a distinct mechanism for R\'enyi-dependent infrared scales, yielding a leading scale $\alpha m_1$ for generic R\'enyi indices below one and $m_1$ at and above one, with an exceptional cancellation of the fractional winding mechanism at half index. These results demonstrate how quantum magic can reveal spectral information beyond the bulk particle content of a massive quantum field theory.}

\begin{document}
\maketitle
\flushbottom

\section{Introduction}
\label{sec:intro}

Quantum information measures can reveal universal properties of quantum many-body systems and quantum field theories. Entanglement entropy is a particularly fruitful example: at a conformal critical point, the logarithmic dependence of the interval entropy on its length is fixed by the central charge \cite{Holzhey:1994Entropy,Calabrese:2004Entanglement}. Away from criticality, entanglement also contains information about the excitation spectrum. For an interval of length $r$ in the infinite-volume vacuum of a massive relativistic theory with a unique vacuum, the large-distance correction to the von Neumann entropy contains the universal term
\begin{equation*}
 S_{\rm vN}(r)-S_{\rm vN}(\infty)=-\frac18\sum_a K_0(2m_a r)+\cdots,
\end{equation*}
where $m_a$ are the particle masses in units with relativistic velocity one and $K_0$ is a modified Bessel function. This result was derived from the form-factor expansion of branch-point twist-field correlators for integrable theories with diagonal scattering \cite{Cardy:2008Twist}; extensions beyond integrability and to theories with backscattering are discussed in \cite{Doyon:2009Massive,CastroAlvaredo:2008Backscatter,CastroAlvaredo:2009MassiveReview}.

The spectral information depends on the observable and its geometry. At fixed R\'enyi index $n>1$, single-particle contributions can appear, as demonstrated for the magnetic Ising theory \cite{CastroAlvaredo:2017E8Renyi}; finite-volume truncated-conformal-space studies illustrate the challenges of resolving individual exponential scales \cite{Palmai:2016TCSA,CastroAlvaredo:2017E8Renyi}. Physical boundaries and integrable defects introduce additional spectral data \cite{CastroAlvaredo:2009Review,Jiang:2017Topological,Jiang:2017NonTopological}. Even without physical boundaries, selective measurements can generate boundary conditions in path-integral representations of entanglement \cite{Rajabpour:2015PostMeasurement,Rajabpour:2016PartialMeasurement,Numasawa:2016Projections,Najafi:2016Measurements}.

A natural question is whether quantum magic provides complementary spectral information. While spatial entanglement characterizes correlations between subsystems, magic, or nonstabilizerness, characterizes aspects of a quantum state that cannot be captured within the stabilizer formalism. Its operational motivation comes from universal quantum computation with Clifford operations supplemented by nonstabilizer states \cite{Bravyi:2005Magic,Veitch:2014Resource}. The stabilizer R\'enyi entropy (SRE), defined through moments of Pauli expectation values, vanishes on pure stabilizer states, is additive on tensor products and is invariant under Clifford transformations \cite{Leone:2022SRE}; resource monotonicity depends on the index and the allowed operations \cite{Haug:2023Monotones,Leone:2024Monotonicity}. Unlike interval entanglement, the SRE requires no bipartition and depends on the choice of Pauli axes up to Clifford equivalence. Its applications to many-body wave functions include the critical Potts and Ising chains \cite{Liu:2022ManyBody,White:2021CFT,Oliviero:2022Ising,Tarabunga:2023PauliMarkov,Liu:2025QMC,Collura:2026Gaussian}.

Conformal boundaries and boundary entropy \cite{Cardy:1989boundary,Affleck:1991g} play a central role in basis-dependent wave-function entropies \cite{Stephan:2009Shannon,Stephan:2011Renyi} and in entropic descriptions of boundary RG flows \cite{Casini:2016gTheorem}. A replica field-theory construction relates the universal size-independent contribution to the SRE to conformal boundary entropy \cite{Hoshino:2025CFT}, subsequently extended to conformal defects and their fusion rules \cite{Hoshino:2025Fusion}. Stabilizer--Shannon correspondences, crossovers away from criticality, finite-temperature boundary data and the distinction between critical boundary configurations have been investigated in \cite{Ramirez:2026Equivalence,Khasseh:2026Crossovers,Khasseh:2026FiniteTemperature,Rajabpour:2026BoundarySpectroscope}. Linked-cluster methods provide a complementary approach to the thermodynamic-limit SRE and its critical singularities \cite{Gelfand:1990Clusters,Rajabpour:2026ThermodynamicMagic}.

Here we investigate the massive continuation of the boundary formulation. For integer SRE index $\alpha\geq2$, folding the replica path integral introduces an effective boundary extending around the circumference, even in a homogeneous periodic system. We refer to the boundary specified by the Pauli basis as the Pauli boundary. Its finite vacuum overlap is described by a massive boundary $g$-function. Boundary reflection and bootstrap theory \cite{Sklyanin:1988Boundary,Ghoshal:1994boundary,Fring:1994Bootstrap}, together with boundary thermodynamics and exact integrable $g$-functions \cite{LeClair:1995Boundary,Chatterjee:1996Boundary,Dorey:2004g,Dorey:2006reflection}, provide the framework for interpreting these overlaps. When the rotated channel admits an ordinary boundary trace, propagating particles and localized boundary excitations contribute to the infrared expansion. The latter can produce decay scales below the lightest bulk mass. Bulk integrability alone, however, does not guarantee integrability of the Pauli boundary.

We study the universal nonextensive contribution to the SRE of a periodic chain of $L$ sites and lattice spacing $a_0$. With microscopic coupling $\lambda$, entropy per site $s_\alpha(\lambda)$, circumference $\ell=La_0$ and lightest rest mass $m=m_1$, the scaling function is
\begin{equation*}
 \Phi_\alpha(x)=\lim_{\substack{ma_0\to0,\ L\to\infty\\mLa_0=x}}
 [M_\alpha(L,\lambda)-Ls_\alpha(\lambda)],\qquad x=m_1\ell,
\end{equation*}
where the limit is taken along the specified scaling trajectory, whenever it exists; see section~\ref{subsec:boundary} for the formal definitions. The extensive contribution is subtracted at the same microscopic coupling before the limit. Numerically, the same-coupling combination $2M_\alpha(L,\lambda)-M_\alpha(2L,\lambda)$ cancels the extensive contribution and tends to $\mathcal D_\alpha(x)=2\Phi_\alpha(x)-\Phi_\alpha(2x)$. The two integrable relevant perturbations of the Ising conformal field theory \cite{Zamolodchikov:1989Perturbations} provide complementary settings, with bulk input from factorized scattering and the thermodynamic Bethe ansatz \cite{Zamolodchikov:1979Factorized,Zamolodchikov:1990TBA}.

In the thermal Ising field theory, the bulk is a free massive Majorana theory, but the boundary associated with the integer-index SRE couples the replicas. At half index the exact thermal crossover is monotonic. For the second SRE, microscopic perturbative expansions through order 48, conformally constrained Pad\'e resummation and continuum extrapolation yield a scaling function in close agreement with an independent reconstruction from complete Pauli sums. The resulting scaling function changes sign, develops a positive maximum and decays towards zero, with this qualitative behaviour persisting across alternative extrapolation schemes. The two indices thus probe different boundary structures of the same free bulk theory; a controlled continuum error bound remains unavailable.

The magnetic Ising field theory has an interacting spectrum of eight stable particles with the $E_8$ mass ratios \cite{Zamolodchikov:1989E8,Delfino:2004Ising}. An exact overlap correspondence for ferromagnetic Ising ground states \cite{Khasseh:HalfIndex} reduces the half-index SRE to two single-copy boundaries. When their scaling limits exist,
\begin{equation*}
 \Phi_{1/2}^{E_8}(x)=2\ln g_+(x)+2\ln g_f(x),
\end{equation*}
where $g_+$ and $g_f$ describe the aligned fixed and free order-parameter boundaries. Quantitative comparisons support the identification of $g_+$ with the known minimal integrable solution \cite{Dorey:2006reflection}, whose expansion contains all eight bulk-particle scales. For the physical free boundary, resummed connected microscopic expansions and direct periodic-chain overlaps give closely agreeing continuum crossover estimates, with ultraviolet constraints from conformal perturbation theory. The competition between the two contributions gives a nonmonotonic reconstructed magic crossover.

\begin{figure}[!htbp]
 \centering
 \includegraphics[width=.76\textwidth]{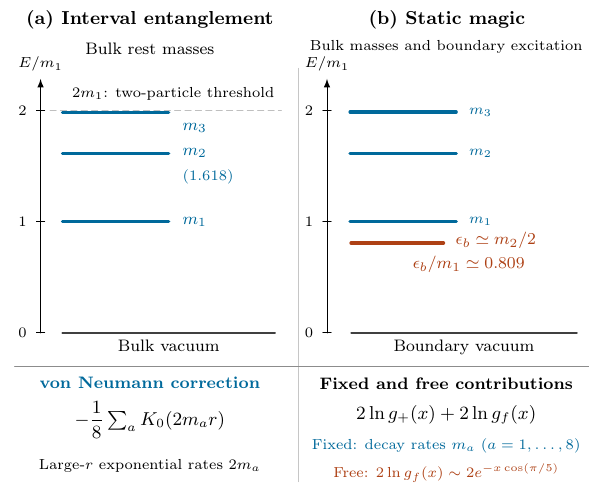}
 \caption{Complementary spectral information in the magnetic Ising field theory. (a) Bulk rest masses and the associated von Neumann interval-entropy correction. (b) Bulk mass scales in the fixed-boundary contribution to the half-index SRE and the conjectured localized free-boundary excitation $\epsilon_b=m_2/2$. Only the first three of the eight bulk masses are drawn, to highlight the subgap scale. The bulk mass markers in (b) denote spectral thresholds, not discrete boundary levels. The free-boundary asymptote assumes a single nondegenerate lowest boundary excitation (section~\ref{subsec:localized}). Here $x=m_1\ell$.}
 \label{fig:intro-spectral-channels}
\end{figure}

Numerical evidence and integrable fusion arguments support the conjecture that a localized free-boundary excitation has energy $\epsilon_b=m_2/2=m_1\cos(\pi/5)$, a scale encountered in exceptional boundary-bootstrap solutions \cite{Riva:2001boundary}. Under the ordinary-trace, unique-vacuum and isolated nondegenerate level assumptions discussed in section~\ref{subsec:localized}, and in the absence of competing lighter or equally light levels, this gives
\begin{equation*}
 \Phi_{1/2}^{E_8}(x)\sim2e^{-x\cos(\pi/5)},\qquad x\to\infty.
\end{equation*}
Figure~\ref{fig:intro-spectral-channels} summarizes the physical distinction. The same bulk masses give rise to exponential rates $2m_a$ in the von Neumann interval entropy and to single-particle rates $m_a$ in the fixed-boundary contribution to magic. The free boundary introduces an additional scale, $\epsilon_b<m_1$, which can dominate the infrared behaviour of the SRE. Magic thus retains information about the bulk particles while also probing excitations associated with the observable-induced boundary in a periodic system. The complete free-boundary scattering data and the subleading free-boundary amplitudes remain unresolved.

\FloatBarrier

For general R\'enyi index, however, an exponential scale below the bulk mass gap need not correspond to a localized boundary excitation. In the magnetic theory, connected winding expansions and complete Pauli sums motivate a fractional decay scale $\alpha m_1$ for generic indices below one, arising from the nonlinear weighting of complementary propagation paths. The cancellation of this mechanism at half index provides an explanation for its exceptional role in probing the localized boundary excitation.

The paper is organized as follows. Section~\ref{sec:framework} develops the boundary formulation and its massive spectral expansion. Section~\ref{sec:thermal} investigates the thermal crossover, and section~\ref{sec:magnetic} presents the fixed and free magnetic contributions at half index and their combined spectral structure. Section~\ref{subsec:fractional-winding} investigates the dependence of the magnetic infrared rate on the R\'enyi index and the fractional winding mechanism. Section~\ref{sec:conclusions} discusses the implications and open questions. Supporting derivations and numerical methods are collected in the appendices.

\section{Quantum magic and massive boundary \texorpdfstring{$g$}{g}-functions}
\label{sec:framework}

\subsection{Boundary formulation of stabilizer R\'enyi entropy}
\label{subsec:definitions}
\label{subsec:replica}

For a normalized pure state $\ket\psi$ of $L$ qubits, let $\Pauli=\{I,X,Y,Z\}^{\otimes L}$, without overall phases. Pauli orthogonality implies that $p_\psi(P)=2^{-L}|\langle\psi|P|\psi\rangle|^2$ is a probability distribution. The stabilizer R\'enyi entropy (SRE) \cite{Leone:2022SRE}, for $\alpha>0$, $\alpha\ne1$, is
\begin{align}
 Q_\alpha[\psi]&=2^{-L}\sum_{P\in\Pauli}|\langle\psi|P|\psi\rangle|^{2\alpha},
 \label{eq:Qalpha}\\
 M_\alpha[\psi]&=\frac{\ln Q_\alpha[\psi]}{1-\alpha}
 =\frac{1}{1-\alpha}\ln\sum_P p_\psi(P)^\alpha-L\ln 2.
 \label{eq:SREdef}
\end{align}
All logarithms are natural. The entropy vanishes on pure stabilizer states; $\alpha\to1$ gives the Shannon entropy of $p_\psi$ minus $L\ln2$. We consider the normalized, nondegenerate finite-volume ground state $\ket{\Omega_L(\lambda)}$ of a periodic Hamiltonian, with $\lambda$ denoting the microscopic coupling generically. We suppress the coupling dependence when unambiguous. The SRE is invariant under Clifford transformations but not generic basis changes; resource monotonicity depends on the index and allowed operations \cite{Haug:2023Monotones,Leone:2024Monotonicity}.

For integer $\alpha\geq2$, the reality of Pauli expectation values gives a replica representation \cite{Haug:2023MPS,Hoshino:2025CFT,Hoshino:2025Fusion} with $2\alpha$ copies:
\begin{align}
 \widehat o_{\alpha,j}&=\frac12\left[I_j^{\otimes2\alpha}+X_j^{\otimes2\alpha}+Y_j^{\otimes2\alpha}+Z_j^{\otimes2\alpha}\right],
 \label{eq:local-defect}\\
 \Dmagic&=\prod_{j=1}^L\widehat o_{\alpha,j}.
 \label{eq:global-defect}
\end{align}
Operators supported on distinct sites commute, and expansion of the product selects precisely one Pauli matrix per site. It follows directly that
\begin{equation}
 Q_\alpha(L)=\left\langle\Omega_L^{\otimes2\alpha}\middle|\Dmagic\middle|\Omega_L^{\otimes2\alpha}\right\rangle.
 \label{eq:defect-expectation}
\end{equation}
We use the same-copy convention, which gives the same Pauli moment as the conjugate-replica convention of \cite{Hoshino:2025CFT}, although the local operators differ at odd $\alpha$. The local normalization accounts for $2^{-L}$; the identity requires neither Gaussianity nor integrability (see also \cite{Rajabpour:2026ThermodynamicMagic}).

In the Euclidean ground-state expectation, $\Dmagic$ is a line defect around the spatial circumference. Folding at this line \cite{Oshikawa:1997Folding} gives a boundary of a $4\alpha$-copy theory. Massive integrable defects and their scattering data have been studied in \cite{Delfino:1994Defect}; unlike defect entanglement \cite{Jiang:2017Topological,Jiang:2017NonTopological}, the Pauli moment requires no branch-point insertion. In a product basis of the $2\alpha$ replicas, the folded state is
\begin{equation}
 |\mathcal B_\alpha\rangle=\sum_{s,t}\langle t|\Dmagic|s\rangle^*\,|s\rangle\otimes|t\rangle,
 \label{eq:folded-state}
\end{equation}
where $s,t$ label the configurations on the two sides. With $|\boldsymbol\Omega\rangle=|\Omega_L\rangle^{\otimes2\alpha}$ and complex conjugation taken in this basis, vectorization of \eqref{eq:defect-expectation} yields
\begin{equation}
 Q_\alpha(L)=\langle\mathcal B_\alpha|\boldsymbol\Omega\otimes\boldsymbol\Omega^*\rangle.
 \label{eq:folded-overlap}
\end{equation}
The reference boundary $\mathcal B_{\rm id}$, obtained by replacing $\Dmagic$ with the identity, has overlap one. Equation \eqref{eq:folded-overlap} is a single overlap, not its modulus squared. Both tensors factorize over spatial sites, but the boundary couples replicas even when the bulk copies are independent.

\subsection{Massive scaling and spectral content}
\label{subsec:boundary}
\label{subsec:infrared}

We use relativistic units with velocity one, circumference $\ell=La_0$ and $x=m\ell$, where $m=m_1$ is the lightest rest mass; a lattice gap $\Delta$ corresponds to $m=\Delta/v$ for velocity $v$. At fixed microscopic parameters $\lambda$, define
\begin{align}
 s_\alpha(\lambda)&=\lim_{L\to\infty}L^{-1}M_\alpha(L,\lambda),\\
 \delta M_\alpha(L,\lambda)&=M_\alpha(L,\lambda)-Ls_\alpha(\lambda).
 \label{eq:bulk-subtraction}
\end{align}
If the massive scaling limit exists, set
\begin{equation}
 \Phi_\alpha(x)=\lim_{\substack{ma_0\to0,\ L\to\infty\\mLa_0=x}}\delta M_\alpha(L,\lambda).
 \label{eq:scaling-function}
\end{equation}
The subtraction removes the full extensive term at the same coupling. We use $\Phi_\alpha^{\rm th}$ and $\Phi_\alpha^{E_8}$ for the thermal and magnetic scaling functions, respectively, and suppress theory labels on scaling functions, steps and boundary functions when unambiguous. In lattice calculations, model-dependent realizations of $x$ approach $m\ell$ in the scaling limit but need not equal the finite-lattice gap times $\ell/v$. Boundary scaling fields must be specified along the trajectory; the infrared limit follows the continuum scaling limit. Unlike the finite-temperature critical-chain setting of \cite{Khasseh:2026FiniteTemperature}, $x$ here measures the zero-temperature bulk mass times the circumference.

For a boundary $B$ with positive vacuum overlap, define
\begin{equation}
 G_B(\ell)\equiv\langle B|0_\ell\rangle=e^{-\ell e_B}g_B(\ell),
 \label{eq:g-def}
\end{equation}
where $e_B$ removes the extensive boundary energy. At criticality $g_B$ is the conformal boundary degeneracy \cite{Affleck:1991g}; its massive extension is described by boundary thermodynamics \cite{LeClair:1995Boundary,Dorey:2004g,Pozsgay:2010g,Kostov:2019BoundaryTBA,Caetano:2020gFunction}. Unlike variational boundary states used to describe massive vacua and chiral entanglement \cite{Cardy:2017BulkRG,Lencses:2019Chiral,Konechny:2023RGBoundaries}, the boundary here is specified by the Pauli basis.

For either an ordinary lattice boundary $B$ or a folded boundary $\mathcal B$, a positive overlap admits the same thermodynamic subtraction. For the folded tensors the overlap is
\begin{equation}
 G_{\mathcal B}(L,\lambda)=\langle\mathcal B|\boldsymbol\Omega\otimes\boldsymbol\Omega^*\rangle.
 \label{eq:folded-boundary-defs}
\end{equation}
Using $B$ as a generic boundary label in the subtraction prescription, define
\begin{align}
 b_B(\lambda)&=\lim_{L\to\infty}L^{-1}\ln G_B(L,\lambda),\\
 \ln g_B(x)&=\lim_{\substack{ma_0\to0,\ L\to\infty\\mLa_0=x}}
 [\ln G_B(L,\lambda)-Lb_B(\lambda)].
 \label{eq:folded-g-limit}
\end{align}
For integer $\alpha\geq2$, equations \eqref{eq:SREdef} and \eqref{eq:folded-overlap} give, whenever the massive scaling limits exist,
\begin{equation}
 \Phi_\alpha(x)=\frac{1}{1-\alpha}\ln\frac{g_{\mathcal B_\alpha}(x)}{g_{\mathcal B_{\rm id}}(x)} .
 \label{eq:magic-g}
\end{equation}
This extends the conformal boundary-entropy relation \cite[eq.~(35)]{Hoshino:2025CFT} to the massive scaling regime when the limits exist. In the exact lattice normalization $g_{\mathcal B_{\rm id}}=1$. The overlap definition does not require boundary integrability or an ordinary positive strip trace. Half index is treated separately in section~\ref{sec:half}; the real-index analysis in section~\ref{subsec:fractional-winding} uses Pauli moments without assuming analytic continuation of the replica boundary. To cancel the extensive term directly on the lattice, we use the same-coupling step
\begin{equation}
 \begin{aligned}
 D_\alpha(L,\lambda)&=2M_\alpha(L,\lambda)-M_\alpha(2L,\lambda),\\
 \mathcal D_\alpha(x)&=2\Phi_\alpha(x)-\Phi_\alpha(2x).
 \end{aligned}
 \label{eq:step-scaling}
\end{equation}
Along a model-specific scaling trajectory $\lambda=\lambda_L(x)$ we use the shorthand
\begin{equation}
 D_\alpha(L,x)\equiv D_\alpha(L,\lambda_L(x)).
 \label{eq:step-trajectory}
\end{equation}
The coupling is fixed by the base length $L$ and kept identical on both rings. In the scaling limit of \eqref{eq:scaling-function}, $D_\alpha(L,x)\to\mathcal D_\alpha(x)$.

For any function $F$ with dyadic step $d_F(x)=2F(x)-F(2x)$, iteration gives
\begin{equation}
 F(x)=\sum_{j=0}^{N-1}\frac{d_F(2^jx)}{2^{j+1}}+\frac{F(2^Nx)}{2^N}.
 \label{eq:dyadic-finite}
\end{equation}
If $2^{-N}F(2^Nx)\to0$ as $N\to\infty$, as holds for a bounded infrared scaling function, the unique reconstruction within this class is
\begin{equation}
 F(x)=\sum_{j=0}^{\infty}\frac{d_F(2^jx)}{2^{j+1}}.
 \label{eq:dyadic-general}
\end{equation}

The spectral interpretation follows from the two cylinder channels for boundaries $B,C$ separated by Euclidean distance $T$:
\begin{align}
 Z_{BC}(T,\ell)&=\langle B|e^{-T H_{\rm circ}(\ell)}|C\rangle\\
 &=\operatorname{Tr}_{\mathcal H_{BC}(T)}e^{-\ell H_{BC}^{\rm strip}(T)}.
 \label{eq:cylinder-channels}
\end{align}
Here $H_{\rm circ}$ is the circle Hamiltonian with ground-state energy $E_0(\ell)$, and $H_{BC}^{\rm strip}$ is the strip Hamiltonian on the interval of width $T$. For a nondegenerate periodic vacuum and compatible positive overlaps, the large-$T$ limit gives
\begin{equation}
 \ln Z_{BC}(T,\ell)=-T E_0(\ell)-\ell(e_B+e_C)+\ln g_B(\ell)+\ln g_C(\ell)+o(1),
 \label{eq:boundary-excess}
\end{equation}
as $T\to\infty$ at fixed $\ell$. Thus $\ln g_B+\ln g_C$ is the boundary thermal excess of the strip at inverse temperature $\ell$. The ordinary-trace interpretation requires an appropriate continuum boundary and matching sectors: any projections or insertions must be carried through the channel interchange.

For an ordinary boundary trace with a unique boundary ground state and one isolated nondegenerate localized level of energy $0<\epsilon_B<m$, the discrete contribution to $\ln g_B$ is
\begin{equation}
 \ln(1+e^{-\ell\epsilon_B})=e^{-\ell\epsilon_B}-\tfrac12e^{-2\ell\epsilon_B}+\cdots.
 \label{eq:bound-log}
\end{equation}
In the absence of lighter or equally light levels, it determines the leading boundary correction. The logarithm describes the discrete part only, not a factorization of the entire boundary partition function; scattering on excited boundaries and further levels can generate additional terms.

For a propagating particle of mass $m_a$, the energy is $m_a\cosh\theta$. For regular diagonal elastic reflection $R_{B,a}(\theta)=e^{i\delta_{B,a}(\theta)}$, its single-particle term in $\ln g_B$ is
\begin{equation}
 f^{(1)}_{B,a}(\ell)=\eta_{B,a}e^{-m_a\ell}+\frac{1}{2\pi}\int_0^\infty\!\dd\theta\,\delta'_{B,a}(\theta)e^{-m_a\ell\cosh\theta}.
 \label{eq:one-particle-g}
\end{equation}
The threshold-counting term is $\eta_{B,a}=-1/4$ for the usual excluded zero-momentum state, or $+1/4$ if included under regular counting; a threshold resonance or sector projection can change this prescription. This expression follows from the boundary contribution to the standing-wave density or the leading connected term of the exact integrable $g$-function \cite{Sklyanin:1988Boundary,Ghoshal:1994boundary,Fring:1994Bootstrap,Dorey:2004g,Dorey:2006reflection,Pozsgay:2010g,Kostov:2019BoundaryTBA}. For regular even phase derivatives the integral behaves as $\delta'_{B,a}(0)e^{-m_a\ell}/\sqrt{8\pi m_a\ell}$, with higher algebraic corrections. Inelastic or conversion channels require a more general scattering density. The distinction between bulk mass scales and localized boundary scales is central to the magnetic results below. The ordinary boundary spectral interpretation does not automatically extend to arbitrary real index: nonlinear Pauli moments can generate fractional exponential scales without a corresponding localized particle, as discussed in section~\ref{subsec:fractional-winding}.

\subsection{Single-copy boundaries at index one half}
\label{sec:half}
\label{subsec:boundary-g}
\label{subsec:positivity}

For ferromagnetic Ising ground states an exact half-index correspondence \cite{Khasseh:HalfIndex} avoids the replica boundary altogether. In order-$Z$ axes it applies to
\begin{equation}
 H=-\sum_{i<j}J_{ij} Z_i Z_j-\sum_i\Gamma_i X_i-\sum_i h_i Z_i,
 \qquad J_{ij},h_i\geq0,\quad \Gamma_i>0.
 \label{eq:positive-H}
\end{equation}
without Gaussianity or integrability assumptions (see also \cite{Miyao:2016Griffiths,Ramirez:2026Equivalence}). Returning by a Clifford interchange to the order-$X$ axes used below, define
\begin{equation}
 \begin{aligned}
 \ket{F_+}&=\ket{+x}^{\otimes L}, & G_+&=\langle F_+|\Omega_L\rangle,\\
 \ket{F_f}&=\ket{\mathbf0}=\ket{0}^{\otimes L}, & G_f&=\langle F_f|\Omega_L\rangle.
 \end{aligned}
 \label{eq:half-overlaps}
\end{equation}
The first product fixes the positive order parameter and the second is uniform in its eigenbasis. For these positive overlaps, the exact identity is \cite{Khasseh:HalfIndex}
\begin{equation}
 M_{1/2}(L)=L\ln2+2\ln G_+(L)+2\ln G_f(L).
 \label{eq:half-identity}
\end{equation}
The factors of two come from the R\'enyi index. Applying the common subtraction prescription \eqref{eq:folded-g-limit} to the ordinary fixed-positive and free boundaries gives $\ln g_B(x)$ when their scaling limits exist. The free-state normalization contributes only to the extensive part. We obtain
\begin{align}
 s_{1/2}&=\ln2+2b_++2b_f,\\
 \Phi_{1/2}(x)&=2\ln g_+(x)+2\ln g_f(x).
 \label{eq:half-g}
\end{align}
{\emergencystretch=2em
The relation between product-state overlaps, Shannon--R\'enyi entropies and conformal boundary entropies at Ising criticality was established in \cite{Stephan:2010Line,Stephan:2010Geometric}.\par}

The two contributions can be evaluated separately using
\begin{equation}
 \begin{aligned}
 D_B(L,\lambda)&=2\ln G_B(L,\lambda)-\ln G_B(2L,\lambda),\\
 d_B(x)&=2\ln g_B(x)-\ln g_B(2x).
 \end{aligned}
 \label{eq:half-step}
\end{equation}
As in \eqref{eq:step-trajectory}, write $D_B(L,x)=D_B(L,\lambda_L(x))$, with identical microscopic parameters on both rings; in the scaling limit $D_B(L,x)\to d_B(x)$. Equation \eqref{eq:half-identity} gives
\begin{equation}
 \begin{aligned}
 D_{1/2}(L,\lambda)&=2D_+(L,\lambda)+2D_f(L,\lambda),\\
 \mathcal D_{1/2}(x)&=2d_+(x)+2d_f(x).
 \end{aligned}
 \label{eq:half-step-relation}
\end{equation} At the critical Ising boundary fixed points $g_+(0)=2^{-1/2}$ and $g_f(0)=1$ \cite{Affleck:1991g,Dorey:2006reflection}, giving $\Phi_{1/2}(0)=-\ln2$. No integrability of the two boundaries is assumed in this reduction.

\section{Quantum magic in the thermal Ising field theory}
\label{sec:thermal}
\label{sec:winding}

The thermal perturbation of the Ising conformal field theory has a free massive Majorana bulk spectrum. At index one half the two single-copy boundary contributions can be determined analytically. At integer indices the Pauli boundary couples the replicas, and the magic crossover is nontrivial even in this free bulk theory. We investigate the latter through microscopic perturbation theory and independent finite-ring calculations.

\subsection{Thermal scaling limit and exact half-index crossover}
\label{subsec:thermal-scaling}

Consider the Hamiltonian
\begin{equation}
 H_L(\lambda)=-h\sum_{j=1}^L Z_j-h\lambda\sum_{j=1}^L X_jX_{j+1},
 \qquad X_{L+1}=X_1,\qquad \lambda=J/h,
 \label{eq:tfi-hamiltonian}
\end{equation}
where $h>0$ is the transverse field and $J$ the exchange coupling. We approach criticality from the paramagnetic phase $0\leq\lambda<1$, with the product-state ground state $\ket{\mathbf0}=\ket0^{\otimes L}$ at $\lambda=0$.

In the paramagnetic chain \eqref{eq:tfi-hamiltonian}, Jordan--Wigner and Bogoliubov transformations \cite{Lieb:1961,Pfeuty:1970} give dimensionless momentum $k$ and energy
\begin{equation}
 \epsilon(k)=2h E(k),\qquad E(k)=\sqrt{1-2\lambda\cos k+\lambda^2}.
 \label{eq:tfi-dispersion}
\end{equation}
The gap is $2h(1-\lambda)$ and the limiting velocity is $v=2ha_0$. With the conventions of section~\ref{subsec:boundary}, the continuum rest mass is thus $m=(1-\lambda)/a_0$ to leading scaling order. It is convenient to introduce a dimensionless inverse length on the lattice,
\begin{equation}
 \mu=-\ln\lambda,\qquad x=\mu L,
 \label{eq:thermal-x}
\end{equation}
for $0<\lambda<1$, where $\mu$ is the nearest complex-momentum singularity. Then $x=\mu L$ tends to $m\ell$ in the scaling limit, distinct from $L\to\infty$ at fixed $\lambda$.

For the half-index SRE, the single-copy relation \eqref{eq:half-g} gives an exact analytical benchmark. In the boundary conventions of section~\ref{sec:half}, the massive Ising $g$-functions are \cite{Chatterjee:1996Boundary,Dorey:2004g}
\begin{align}
 \ln g_f(x)&=-\frac14\ln(1+e^{-x})+\frac{1}{2\pi}\int_0^\infty\frac{\ln(1+e^{-x\cosh\theta})}{\cosh\theta}\,\dd\theta,
 \label{eq:thermal-free-g}\\
 \ln g_+(x)&=-\frac14\ln(1+e^{-x})-\frac{1}{2\pi}\int_0^\infty\frac{\ln(1+e^{-x\cosh\theta})}{\cosh\theta}\,\dd\theta.
 \label{eq:thermal-fixed-g}
\end{align}
The free-boundary expression follows also from an all-order microscopic winding resummation (appendix~\ref{app:winding}); the boundary labels are fixed by their ultraviolet $g$-factors, $g_f(0)=1$ and $g_+(0)=2^{-1/2}$, interchanging the labels in eqs.~(B.3) and (B.4) of \cite{Dorey:2004g}. The rapidity integrals cancel in the full half-index entropy, recovering the known crossover \cite{Khasseh:2026Crossovers}
\begin{equation}
 \Phi_{1/2}^{\rm th}(x)=2\ln g_+(x)+2\ln g_f(x)=-\ln(1+e^{-x}).
 \label{eq:thermal-half-crossover}
\end{equation}
It increases monotonically from $-\ln2$ to zero, with the infrared expansion
\begin{equation}
 \Phi_{1/2}^{\rm th}(x)=-e^{-x}+\frac12e^{-2x}-\frac13e^{-3x}+O(e^{-4x}).
\end{equation}
Although each boundary contribution contains a rapidity continuum, the full entropy has a pure exponential leading correction at the bulk mass scale. This will provide a useful contrast with the additional subgap scale in the magnetic theory. The cancellation at index one half does not solve the coupled replica boundary at integer indices.

\subsection{Universal crossover at the second R\'enyi index}
\label{subsec:thermal-full-numerics}
\label{subsec:clusters}

At index two the Pauli boundary couples the replicas, so the exact solution of the free Majorana bulk does not determine the boundary overlap. The conformal boundary entropy \cite[eq.~(125)]{Hoshino:2025CFT}, also obtained from the critical-chain correspondence with Shannon R\'enyi entropies \cite{Ramirez:2026Equivalence}, fixes the ultraviolet endpoint to
\begin{equation}
 \Phi_2^{\rm th}(0)=\mathcal D_2(0)=-\frac12\ln 2\equiv D_*.
 \label{eq:thermal-cft-endpoint}
\end{equation}
We eliminate the extensive entropy by specializing the same-coupling step \eqref{eq:step-scaling} to the thermal trajectory:
\begin{align}
 D_2(L,x)&=2M_2(L,\lambda)-M_2(2L,\lambda),\qquad \lambda=e^{-x/L},\nonumber\\
 &=2\delta M_2(L,\lambda)-\delta M_2(2L,\lambda),
 \label{eq:thermal-step-split}\\
 \mathcal D_2(x)&=\lim_{L\to\infty}D_2(L,x)=2\Phi_2^{\rm th}(x)-\Phi_2^{\rm th}(2x).
 \label{eq:thermal-continuum-step}
\end{align}
The connected bond expansion about the product state \cite{Gelfand:1990Clusters,Rajabpour:2026ThermodynamicMagic} gives
\begin{equation}
 D_2(L,x)=\sum_{n=L}^{\infty}d_n(L)e^{-nx/L}.
 \label{eq:thermal-connected-step}
\end{equation}
The first term is a winding contribution proportional to $e^{-x}$; at fixed $x$, higher orders cannot be neglected uniformly in $L$. We extend the connected step coefficients through order 48 for $L=5,\ldots,10$, using formal ground-state perturbation theory and numerical Taylor-coefficient extraction, retaining the exact rational coefficients through order 40 for $L=6,8$. We resum each series by Pad\'e approximants constrained by the conformal endpoint \eqref{eq:thermal-cft-endpoint} and the vanishing derivative of the step at $x=0$ required by thermal duality. The coefficients and approximants are determined without fitting to real-axis crossover data (appendix~\ref{app:thermal-series-extension}).

Independently, we evaluate the complete fourth Pauli moment from the exact Gaussian ground state using Walsh transforms \cite{Sierant:2026Vectors,Huang:2026XOR}, for the same six ring pairs. For each of the two calculations, we estimate the continuum step at fixed $x$ by extrapolating
\begin{equation}
 D_2(L,x)=\mathcal D_2(x)+a(x)L^{-1/2}+b(x)L^{-1}+\cdots.
 \label{eq:thermal-extrapolation-ansatz}
\end{equation}
The critical boundary allows half-power corrections without fixing the correction law. We test alternative powers and size ranges; the direct calculation additionally requires interpolation between sampled $x$ values. The two calculations and their extrapolation sensitivity are specified in appendix~\ref{app:thermal-continuum}.

\begin{figure}[tbp]
 \centering
 \includegraphics[width=\textwidth]{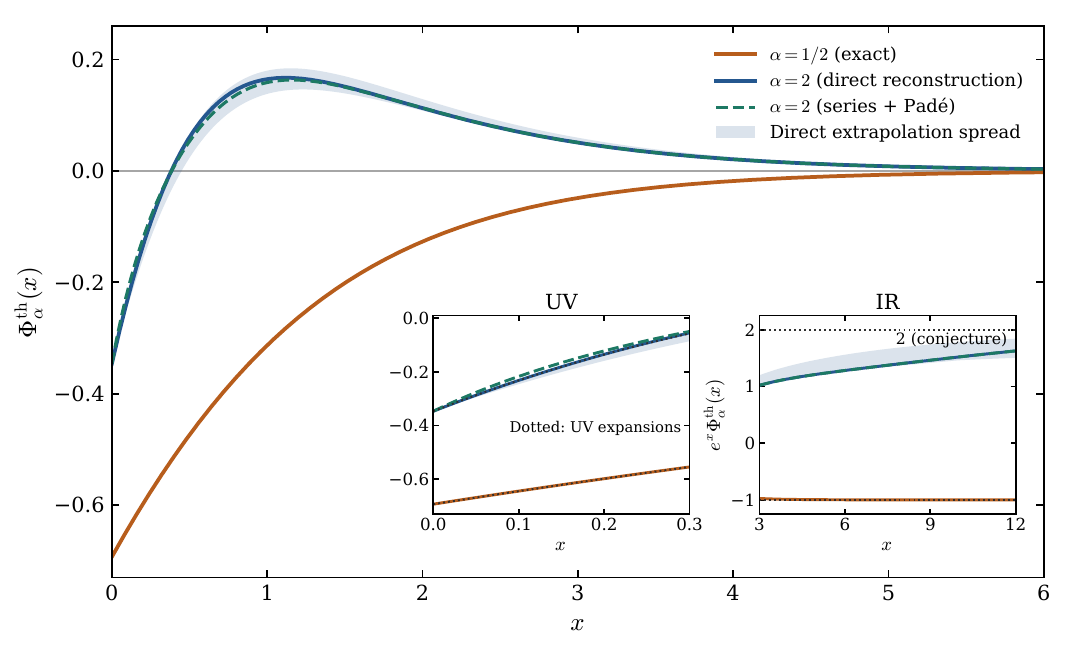}
 \caption{Universal thermal SRE crossovers. The half-index result is exact (orange); the second-index function is reconstructed from the order-48 connected series and Pad\'e resummation (green dashed) and independently from complete Pauli sums (blue solid), using \eqref{eq:thermal-dyadic-reconstruction}. Shading is the pointwise spread of the six direct extrapolations only, not a confidence interval or a Pad\'e error estimate. The UV inset compares the crossovers with the quadratic expansions (dotted): $-\ln2+x/2-x^2/8$ and \eqref{eq:thermal-cpt-phi}. The IR inset shows $e^x\Phi_\alpha^{\rm th}(x)$ with limiting references $-1$ (exact) and $2$ (conjectured). Neither the second-index CPT curvature nor the continuum amplitude of two is imposed in either reconstruction.}
 \label{fig:thermal-continuum}
\end{figure}

The physical scaling function, rather than its step, follows from the general dyadic reconstruction \eqref{eq:dyadic-general} applied to \eqref{eq:thermal-continuum-step}, with boundedness at large $x$:
\begin{equation}
 \Phi_2^{\rm th}(x)=\sum_{j=0}^{\infty}2^{-j-1}\mathcal D_2(2^jx).
 \label{eq:thermal-dyadic-reconstruction}
\end{equation}
Applying this identity separately to the two continuum steps gives the two estimates of $\Phi_2^{\rm th}$ in figure~\ref{fig:thermal-continuum}. Both change sign near $x\simeq0.4$ and develop a positive maximum: the representative series and direct reconstructions give heights $0.1633$ and $0.1673$ at $x=1.16$ and $1.12$, respectively. Their root-mean-square difference over $0\leq x\leq6$ is $0.0039$. Although the microscopic calculations are independent, they share the continuum extrapolation prescription; their agreement tests the resummation rather than removing the common finite-size uncertainty. Across the tested order-48 series and direct extrapolations the maximum remains positive (heights $0.146$--$0.184$; appendix~\ref{app:thermal-series-extension}). This nonmonotonic behaviour contrasts with the exact monotonic half-index crossover: changing the replica boundary qualitatively changes the universal magic crossover even though the bulk theory is unchanged and free.

\subsection{Ultraviolet and infrared structure}
\label{subsec:thermal-asymptotics}

Thermal duality maps the finite-ring even-parity ground state at $\lambda$ to that at $\lambda^{-1}$ by a Clifford transformation on its logical degrees of freedom. Consequently the second-SRE step is even in the signed scaling variable $x$. Assuming a regular continuum expansion, its first correction to \eqref{eq:thermal-cft-endpoint} is quadratic. In boundary conformal perturbation theory the thermal perturbation is $\frac{m}{2\pi}\sum_{a=1}^8\int \dd^2z\,\varepsilon_a(z,\bar z)$, in unit-normalized energy-field conventions. Using the mixed bosonic gluing of the critical replica boundary \cite{Hoshino:2025CFT}, the second-order connected correlation integral (appendix~\ref{app:thermal-cpt}) gives the candidate continuum curvature
\begin{equation}
 \mathcal D_2(x)=D_*+c_2x^2+\cdots,\qquad c_2\simeq1.83261.
 \label{eq:thermal-cpt-step}
\end{equation}
This prediction uses the untwisted energy-field representation of the critical boundary and assumes the regular mass expansion. The direct Pauli-sum curvature extrapolated quadratically in $L^{-1/2}$ is about $1.82$, compared with $1.54$ for a quadratic $L^{-1}$ fit using the largest four sizes. The former is consistent with the conformal calculation, although the available sizes do not establish the correction law uniquely.

In terms of the entropy itself, \eqref{eq:thermal-continuum-step} gives the ultraviolet form
\begin{equation}
 \Phi_2^{\rm th}(x)= -\frac12\ln2+b_2x-\frac{c_2}{2}x^2+\cdots,
 \qquad b_2\simeq1.24,\quad -\frac{c_2}{2}\simeq-0.91631.
 \label{eq:thermal-cpt-phi}
\end{equation}
Here the constant is exact, the linear coefficient is a one-sided numerical slope estimate from the preferred direct reconstruction, and the quadratic coefficient is the conditional CPT prediction. The linear term cancels in step scaling and is sensitive to the full crossover; its estimates range from $1.08$ to $1.24$ across the extrapolations. The UV inset of figure~\ref{fig:thermal-continuum} compares this expansion with both reconstructions. The endpoint is imposed and the slope is estimated from the direct calculation. The series reconstruction agrees well over the crossover but its extrapolated UV curvature is unstable (appendix~\ref{app:thermal-series-extension}); it is not an independent determination of the CPT coefficient.

In the infrared the microscopic winding process gives $\lambda^L=e^{-x}$. Both reconstructions of the full second SRE are consistent with decay on this bulk mass scale. In the IR inset of figure~\ref{fig:thermal-continuum}, their compensated values $e^x\Phi_2^{\rm th}(x)$ nearly coincide, rising from about $1.28$ at $x=6$ to $1.63$ at $x=12$, without reaching a resolved plateau. The exact leading microscopic winding coefficient provides a candidate amplitude of two (appendix~\ref{app:thermal-continuum}). This motivates the continuum infrared conjecture
\begin{equation}
 \Phi_2^{\rm th}(x)\sim 2e^{-x},\qquad x\to\infty.
 \label{eq:thermal-ir-conjecture}
\end{equation}
The Pad\'e reconstruction retains the microscopic winding power, so its agreement with the direct result does not independently establish the continuum infrared exponent or amplitude. The fixed-lattice winding limit and the available sizes do not determine the asymptotic amplitude or the algebraic corrections to the full entropy. The numerical results support a positive, bulk-scale decay, in contrast to the exact negative decay at half index. The magnetic theory below provides a different mechanism: a boundary excitation can introduce a scale below the bulk mass.

\FloatBarrier

\section{Quantum magic in the magnetic Ising field theory}
\label{sec:magnetic}

At index one half the correspondence \eqref{eq:half-g} reduces the interacting magnetic problem to fixed and free single-copy boundaries. The known minimal integrable $g$-function provides the fixed contribution, subject to its identification with the aligned microscopic boundary. We reconstruct the free contribution by microscopic perturbation theory and direct periodic-chain overlaps, and investigate the localized boundary excitation that controls the proposed infrared asymptote.

\subsection{Scaling limit and the integrable fixed boundary}
\label{subsec:e8}\label{subsec:fixed}

We set $J=h$ in \eqref{eq:tfi-hamiltonian} and add a longitudinal field in the order-parameter direction,
\begin{equation}
 H_L(g)=-J\sum_{j=1}^L (X_jX_{j+1}+Z_j+gX_j),\qquad X_{L+1}=X_1,\quad g>0.
 \label{eq:magnetic-H}
\end{equation}
The magnetic scaling limit $g\to0$ is described in units of relativistic velocity one by
\begin{equation}
 \mathcal A=\mathcal A_{\rm Ising}-h_\sigma\int\dd^2 y\,\sigma(y),
 \qquad \langle\sigma(y)\sigma(0)\rangle_{\rm CFT}=|y|^{-1/4}.
 \label{eq:magnetic-action}
\end{equation}
The total scaling dimension of $\sigma$ is $1/8$. The integrable theory has a unique bulk vacuum and eight massive particles $A_a$ with mass ratios $m_a/m_1$ \cite{Zamolodchikov:1989E8,Delfino:2004Ising}. In particular,
\begin{equation}
 \frac{m_2}{m_1}=2\cos\frac{\pi}{5},\qquad \frac{m_3}{m_1}=2\cos\frac{\pi}{30}.
 \label{eq:e8-ratios}
\end{equation}
The remaining ratios are listed in table~\ref{tab:magnetic-masses}. With $\ell=La_0$ and $v=2Ja_0$, the critical lattice spin amplitude and leading matching are
\begin{equation}
 \begin{aligned}
 A_\sigma&=2^{1/12}\exp[3\zeta'(-1)],\\
 h_\sigma&=\frac{\sqrt{A_\sigma}g}{2a_0^{15/8}}.
 \end{aligned}
 \label{eq:magnetic-matching}
\end{equation}
The exact continuum mass--coupling relation \cite{Zamolodchikov:1994mass,Delfino:2004Ising},
\begin{equation}
 m_1=C_\sigma h_\sigma^{8/15},\qquad C_\sigma=4.40490858\ldots,
 \label{eq:magnetic-mass-coupling}
\end{equation}
gives
\begin{equation}
 a_0m_1^{\rm sc}(g)=\frac{c_m}{2}g^{8/15},\qquad
 c_m=2C_\sigma(\sqrt{A_\sigma}/2)^{8/15}\simeq5.41544 .
 \label{eq:e8-mass-scale}
\end{equation}
We use $x=m_1\ell$ in the continuum and $x=La_0m_1^{\rm sc}$ for lattice comparisons. This normalization (appendix~\ref{app:scattering}) fixes the metric factor without fitting a crossover curve; finite-field lattice gaps can differ from $v m_1^{\rm sc}$.

The half-index correspondence gives the exact scaling relation
\begin{equation}
 \Phi_{1/2}^{E_8}(x)=2\ln g_+(x)+2\ln g_f(x),
 \label{eq:magnetic-half-g}
\end{equation}
where $+$ denotes spins fixed parallel to the field and $f$ denotes the free order-parameter boundary. At criticality $g_+(0)=2^{-1/2}$ and $g_f(0)=1$. For a unique massive ground state in each boundary sector, both $g$-functions tend to unity at large $x$.

The minimal reflection solution of \cite{Dorey:2006reflection} has ultraviolet $g$-factor $1/\sqrt{2}$, compatible with a fixed Ising boundary. This makes the minimal solution a natural candidate for the aligned microscopic boundary, an identification that can be tested beyond the ultraviolet limit by comparing the full massive crossover. The bulk thermodynamic Bethe ansatz (TBA) determines the pseudoenergies $\varepsilon_a(\theta;x)$ and hence the logarithmic occupations
\begin{equation}
 \mathcal L_a(\theta;x)=\ln(1+e^{-\varepsilon_a(\theta;x)}).
 \label{eq:tba-occupation-main}
\end{equation}
The reflection kernel is
\begin{equation}
 \phi_{\min,a}(\theta)=\frac{\delta'_{\min,a}(\theta)}{\pi}=-\frac{i}{\pi}\frac{\partial}{\partial\theta}\ln R_{\min,a}(\theta),
 \label{eq:minimal-reflection-kernel}
\end{equation}
with $R_{\min,a}$ the minimal reflection amplitudes and $\delta_{\min,a}$ their reflection phases. The bulk scattering kernels are
\begin{equation}
 \phi_{ab}(\theta)=-\frac{i}{2\pi}\frac{\partial}{\partial\theta}\ln S_{ab}(\theta),
 \label{eq:bulk-kernel-main}
\end{equation}
where $S_{ab}$ is the diagonal bulk scattering amplitude. The operators $\mathcal K_\pm$ act on positive rapidities and use the even and odd combinations, respectively, of the bulk kernels, weighted by the filling factors $1/(1+e^{\varepsilon_b(\theta';x)})$, as specified in appendix~\ref{app:scattering}. The exact integrable $g$-function, with the ground-boundary prescription and massive normalization, is \cite{Dorey:2004g,Dorey:2006reflection,Pozsgay:2010g,Kostov:2019BoundaryTBA}
\begin{align}
 \ln g_{\min}(x)
 &=\frac14\sum_{a=1}^8\int_{\mathbb R}\dd\theta\,
 [\phi_{\min,a}(\theta)-\delta(\theta)-2\phi_{aa}(2\theta)]\mathcal L_a(\theta;x)\nonumber\\
 &\quad+\frac12\ln\frac{\det(1-\mathcal K_-)}{\det(1-\mathcal K_+)} .
 \label{eq:integrable-g-formula}
\end{align}
The pseudoenergy equations and explicit determinant kernels are specified in appendix~\ref{app:scattering}. The determinants retain the connected bulk-scattering terms to all orders.

The identification $g_+(x)\simeq g_{\min}(x)$ is tested through the continuum fixed-boundary step $d_+(x)$ of \eqref{eq:half-step}, obtained from overlaps at the same field on rings of lengths $L$ and $2L$. Across 27 points on $0\leq x\leq10$, the linear $1/L$ extrapolation of the direct steps differs from the minimal integrable prediction by an RMS of $4.48\times10^{-4}$ and a maximum absolute deviation of $1.07\times10^{-3}$, without fitting the mass scale. The connected field expansion through order 40 and its Pad\'e resummation provide a further check (appendix~\ref{subsec:magnetic-numerics}). This agreement supports the identification beyond the critical boundary entropy, but does not prove it.

\subsection{Universal half-index crossover}
\label{subsec:free}

The fixed-boundary identification leaves the free-boundary overlap as the remaining ingredient in the half-index correspondence. For the free boundary, the general step \eqref{eq:half-step} specializes to the magnetic trajectory and cancels the extensive overlap energy:
\begin{align}
 D_f(L,x)&=2\ln G_f(L,g)-\ln G_f(2L,g),\qquad g=\left(\frac{2x}{c_m L}\right)^{15/8},\nonumber\\
 d_f(x)&=\lim_{L\to\infty}D_f(L,x)=2\ln g_f(x)-\ln g_f(2x).
 \label{eq:magnetic-free-step}
\end{align}
The microscopic expansion about the critical chain has only even powers of the longitudinal field: spin reversal maps $H_L(g)$ to $H_L(-g)$ and leaves the free reference state $\ket{F_f}$ invariant. We compute the connected coefficients through field order 40 for $L=6,8,10$ and resum the resulting series in $x^{15/4}$ using pole-free Pad\'e approximants. The $[5/6]$ family, using coefficients through field order 22, is selected by stability under changes of perturbative order, without using the direct overlap data. Independently, we compute the ground-state overlaps at finite field on periodic rings, extending the infrared dataset to base lengths $L=6,8,9,10,11,12$ (physical rings up to 24 spins).

Both routes extrapolate the steps at fixed $x$ in $1/L$. In the direct infrared reconstruction we extrapolate the logarithm of the positive step, which treats the finite-size corrections to an exponentially small quantity as relative corrections. The interpolation and continuation use the numerical data, without imposing the conjectured boundary mass or amplitude. The direct ultraviolet interpolation uses the critical entropy, the leading conformal perturbation coefficient and extrapolated higher Taylor coefficients; the series reconstruction retains its small finite-size critical intercept error. Details and alternative fits are given in appendix~\ref{subsec:magnetic-numerics}.

For a bounded infrared scaling function, the general inversion \eqref{eq:dyadic-general} gives
\begin{equation}
 \ln g_f(x)=\sum_{j=0}^\infty\frac{d_f(2^jx)}{2^{j+1}}.
 \label{eq:free-dyadic}
\end{equation}
Applying this identity to each estimate of $d_f(x)$ and combining it with the minimal fixed-boundary solution gives two reconstructions of the same physical scaling function,
\begin{equation}
 \Phi_{1/2}^{E_8}(x)\simeq2\ln g_{\min}(x)+\sum_{j=0}^\infty\frac{d_f(2^jx)}{2^j}.
 \label{eq:magnetic-reconstruction}
\end{equation}
The approximation denotes the physical fixed-boundary identification and the continuum extrapolation of the free steps, not a truncation of the exact fixed-boundary TBA.

\begin{figure}[!htbp]
 \centering\includegraphics[width=.96\textwidth]{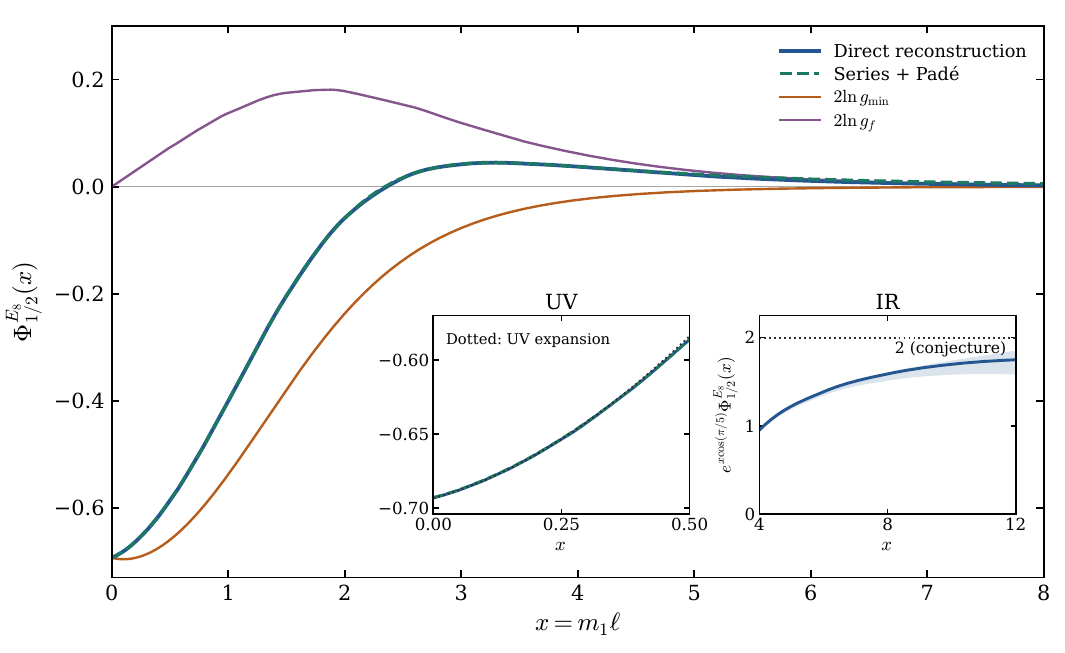}
 \caption{Universal crossover of the half-index SRE in the magnetic Ising field theory. The solid blue and dashed green curves are reconstructed from direct periodic-chain overlaps and connected perturbative expansions with Pad\'e resummation, respectively, using the minimal integrable $g$-function for the fixed-boundary contribution. The orange and purple curves show the separate fixed and free contributions (the latter from direct overlaps). The UV inset compares the reconstructions with the conformal perturbation expansion including the numerically estimated linear term. The IR inset shows the exponentially compensated direct reconstruction and the conjectured asymptotic amplitude of two. Neither the conjectured decay exponent nor its amplitude is imposed in the direct reconstruction. The shaded region is the sensitivity of the direct reconstruction to the tested continuum extrapolations, not a statistical confidence interval or a Pad\'e uncertainty band.}
 \label{fig:magnetic-crossover}
\end{figure}

Figure~\ref{fig:magnetic-crossover} shows that the two reconstructions closely agree in the central crossover. The exact ultraviolet limit is $-\ln2$; the reconstructed entropy changes sign and develops a positive maximum near $x=3.28$, of height $0.04501$ (direct overlaps) or $0.04494$ (series and Pad\'e). This nonmonotonicity, absent at half index in the thermal theory, results from the competition between the negative fixed and positive free contributions. The two microscopic calculations share the minimal-boundary input, related finite-size extrapolation assumptions and the series input to the direct UV interpolation; their agreement tests the resummation, rather than establishing controlled continuum errors. In particular the rational continuation in $x^{15/4}$ decays algebraically at sufficiently large $x$ and is not used to test the exponential infrared law.

\FloatBarrier
\subsection{Ultraviolet structure}

Let $B_+$ and $B_f$ denote the linear subtraction coefficients of the aligned and free boundary expansions, respectively. The critical boundary spin one-point function fixes the leading spin-perturbation correction of the aligned boundary. Under its identification with the minimal solution,
\begin{equation}
 \ln g_{\min}(x)=-\tfrac12\ln2+B_+x+0.11979151\ldots\,x^{15/8}+O(x^{15/4}).
 \label{eq:fixed-physical-uv}
\end{equation}
Spin reversal forbids this first-order response for the free boundary. The integrated critical spin two-point function instead gives (appendix~\ref{app:magnetic-uv})
\begin{equation}
 \ln g_f(x)=B_fx+c_f^{(2)}x^{15/4}+O(x^{15/2}),\qquad c_f^{(2)}\simeq-0.00564232.
 \label{eq:free-uv}
\end{equation}
The linear terms arise from the boundary-energy subtraction and cancel in the corresponding steps. Combining the two expansions yields
\begin{equation}
 \begin{aligned}
 \Phi_{1/2}^{E_8}(x)&=-\ln2+b_Mx+0.23958302\ldots\,x^{15/8}+O(x^{15/4}),\\
 b_M&=2(B_++B_f).
 \end{aligned}
 \label{eq:magnetic-physical-uv}
\end{equation}
The fractional-power coefficient follows from boundary conformal perturbation theory. The linear coefficient $b_M\simeq0.088$ is estimated numerically from the TBA and free-boundary reconstruction. The latter is conditional on a regular one-sided UV expansion, and the dyadic inversion alone does not establish a unique derivative. The UV inset of figure~\ref{fig:magnetic-crossover} compares this expansion with both reconstructions. The second-order fixed-boundary coefficient is not determined here.

\subsection{Infrared structure and localized boundary excitation}
\label{subsec:bulk}\label{subsec:localized}

\paragraph{Localized boundary excitation.}
In the crossed cylinder channel, the free-boundary $g$-function measures the boundary thermal excess of a strip with a physical free end, as in \eqref{eq:boundary-excess}. Its localized energy levels are thus relevant to the periodic-chain SRE. Independent spectra of the magnetic chain with free ends reveal two nearly degenerate subgap excitations localized at the two ends. Pinning the distant end isolates a single excitation. The tested continuum fits give $\epsilon_b/m_1$ between $0.80894$ and $0.80924$ (appendix~\ref{app:magnetic-spectrum}). This motivates the conjecture
\begin{equation}
 \epsilon_b\ \stackrel{?}{=}\ \frac{m_2}{2}=m_1\cos\frac{\pi}{5}.
 \label{eq:boundary-conjecture}
\end{equation}
The integrable dilute $A_3$ lattice model in regime 2 \cite{Bazhanov:1994Dilute,Batchelor:1996boundary,Batchelor:1998Masses} provides further evidence. In the mixed outer/central-height strip the numerical ratio of localized excited and ground double-row eigenvalues approaches the exact second bulk eigenvalue ratio. The central-height critical spectrum is consistent with the free Ising boundary. At lattice nome $0.04$ and strip width 14, the gap divided by the exact lightest lattice mass is $0.808958220$, compared with $M_2/(2M_1)=0.808958140$ (appendix~\ref{app:magnetic-spectrum}). The exact bulk fusion identity relates the second bulk eigenvalue ratio to shifted first-particle ratios, and the factor of one half in the double-row logarithmic derivative then gives $\epsilon_b=m_2/2$ if the boundary eigenvalue relation holds. The boundary relation and its identification with the physical free boundary remain conjectural; the bulk fusion identity alone does not establish a boundary pole.

The second exceptional reflection solution contains candidate levels at $m_1/2$ and $m_2/2$ \cite{Riva:2001boundary}. Generalized Coleman--Thun mechanisms \cite{Dorey:1999ColemanThun} allow the bootstrap to proceed without introducing either level; the need for independent spectral information was emphasized in \cite{Riva:2001boundary}. The strip spectra support the latter excitation, while the lighter level is not observed. The data do not establish the absence of all other levels. The direct periodic-chain overlap steps give an additional test: free-exponent fits of the logarithmically extrapolated steps at $x=8,10,12$ yield rates $0.81757$ (linear extrapolation in $1/L$) and $0.80464$ (quadratic), close to $\cos(\pi/5)=0.80901699\ldots$. The alternative rate $1/2$ is strongly disfavoured (appendix~\ref{app:magnetic-spectrum}). Subleading effects and finite-size uncertainty prevent a precise determination of the continuum exponent.

For an ordinary boundary thermal trace with a unique vacuum and a single nondegenerate subgap level, with no other surviving subgap contributions, the discrete contribution gives the infrared conjecture
\begin{equation}
 \ln g_f(x)=\ln(1+e^{-x\cos(\pi/5)})+O(e^{-x}).
 \label{eq:free-ir-conjecture}
\end{equation}
The remainder allows the usual algebraic threshold dressing. The logarithm describes the isolated-level contribution, not the full crossover or an exact factorization. The minimal fixed contribution decays at the bulk scale or faster. Consequently,
\begin{equation}
 \Phi_{1/2}^{E_8}(x)\sim2e^{-x\cos(\pi/5)},\qquad x\to\infty,
 \label{eq:magnetic-leading}
\end{equation}
conditional on the fixed-boundary identification, the boundary-mass conjecture and the isolated-level counting. The IR inset of figure~\ref{fig:magnetic-crossover} shows the compensated direct reconstruction increasing towards the conjectured amplitude, reaching approximately $1.75$ at $x=12$ (tested extrapolations $1.58$--$1.85$), without imposing this asymptote. It supports the subgap decay scale but does not establish the limiting amplitude.

\paragraph{Bulk particles and boundary harmonics.}
At first order in the TBA occupations the determinant term cancels the explicit bulk-scattering subtraction in \eqref{eq:integrable-g-formula}. The one-particle terms of the minimal boundary are
\begin{equation}
 \begin{aligned}
 \left.\ln g_{\min}(x)\right|_{\text{one-particle}}&=
 \sum_{a=1}^8\left[-\frac14 e^{-m_a\ell}+\frac{1}{2\pi}\int_0^\infty\dd\theta\,\delta'_{\min,a}(\theta)e^{-m_a\ell\cosh\theta}\right],
 \end{aligned}
 \label{eq:fixed-ir}
\end{equation}
with the phase derivative defined in \eqref{eq:minimal-reflection-kernel}. All eight masses occur in this known contribution; the corresponding threshold coefficients and higher connected terms are discussed in appendix~\ref{app:scattering}. This is an expansion by particle content, not an ordered truncation in the eight exponential rates.

The isolated-level contribution, under \eqref{eq:boundary-conjecture}, has the expansion
\begin{equation}
 2\ln(1+e^{-\epsilon_b\ell})=2e^{-\epsilon_b\ell}-e^{-2\epsilon_b\ell}+\tfrac23e^{-3\epsilon_b\ell}+\cdots.
 \label{eq:boundary-harmonics}
\end{equation}
If the conjectured relation $2\epsilon_b=m_2$ holds, the second boundary harmonic coincides with the second bulk particle scale. The full free-boundary scattering amplitudes and possible further levels remain unresolved, and the free contribution can alter or cancel the calculable minimal-boundary coefficients. An exponential rate alone therefore cannot distinguish bulk particles, boundary harmonics and multiparticle thresholds. At half index, the exact single-copy correspondence and independent strip spectra support the interpretation of the leading subgap scale as a localized boundary excitation. Whether such a spectral interpretation extends to other R\'enyi indices, where the single-copy correspondence is no longer available, is the question addressed in the next section.

\FloatBarrier

\section{R\'enyi-index dependence of the magnetic infrared scale}
\label{subsec:fractional-winding}

The preceding section illustrates how the exact single-copy correspondence at half index makes quantum magic sensitive to the spectrum of a physical boundary. Away from this exceptional index, however, the nonlinear weighting of Pauli expectation values can generate infrared scales that need not correspond to physical excitations. We now investigate this possibility in the magnetic Ising field theory, keeping the bulk theory and measurement algebra fixed while varying the R\'enyi index.

Our aim is to determine whether the leading infrared scale continues to reflect the boundary spectrum or instead arises from a distinct mechanism associated with the Pauli moment. To this end, we combine a connected winding expansion, its continuum propagation interpretation and numerical calculations of complete Pauli moments for 30 indices $1/4\leq\alpha\leq4$, using the general step \eqref{eq:step-scaling} on the magnetic scaling trajectory:
\begin{equation}
 \begin{aligned}
 D_\alpha(L,x)&=2M_\alpha(L,g)-M_\alpha(2L,g),\\
 \mathcal D_\alpha(x)&=\lim_{L\to\infty}D_\alpha(L,x)
 =2\Phi_\alpha^{E_8}(x)-\Phi_\alpha^{E_8}(2x),
 \end{aligned}
 \label{eq:magnetic-general-step}
\end{equation}
where $x$ is held fixed and $g=(2x/(c_mL))^{15/8}$ on both rings. For a leading term
\begin{equation}
 \Phi_\alpha^{E_8}(x)\sim A_\alpha x^{p_\alpha}e^{-r_\alpha x},\qquad x\to\infty,\quad r_\alpha>0,
 \label{eq:general-ir-asymptote}
\end{equation}
the term at $2x$ is exponentially smaller, so
\begin{equation}
 \mathcal D_\alpha(x)\sim2A_\alpha x^{p_\alpha}e^{-r_\alpha x}.
 \label{eq:general-ir-step}
\end{equation} For a nonzero step $Y$ of fixed sign in a finite infrared window we define its effective rate by
\begin{equation}
 R[Y]=-\frac{1}{x_2-x_1}\ln\left|\frac{Y(x_2)}{Y(x_1)}\right|.
 \label{eq:general-effective-rate}
\end{equation}
The rate of $\mathcal D_\alpha$ approaches $r_\alpha$ as the window moves into the infrared; on finite rings we use the same definition with $Y$ evaluated at fixed $L$.

\subsection{Fractional winding}
A microscopic explanation follows from an exchange-bond expansion about the tilted product state. Rotating the local axes according to
\begin{equation}
 \begin{aligned}
 Z'_j&=\frac{Z_j+gX_j}{h_0},\\
 X'_j&=\frac{X_j-gZ_j}{h_0},
 \end{aligned}
 \qquad h_0=\sqrt{1+g^2},
 \label{eq:tilted-rotation}
\end{equation}
we introduce a formal exchange-expansion parameter $\lambda$, distinct from the thermal coupling of section~\ref{subsec:thermal-scaling}, whose physical value is $1/h_0$, and write
\begin{equation}
 \frac{H}{Jh_0}=-\sum_j Z'_j-\lambda\sum_j
 (cX'_j+sZ'_j)(cX'_{j+1}+sZ'_{j+1}),\quad
 c=\frac{1}{h_0},\quad s=\frac{g}{h_0}.
 \label{eq:tilted-bond}
\end{equation}
The Pauli basis defining the SRE is not rotated. For certain strings containing an even number of $Y$ operators, the leading expectation on an even ring is the sum of two complementary bond paths, each of length $L/2$:
\begin{equation}
 \langle P\rangle=(A_P+B_P)\lambda^{L/2}+\cdots.
 \label{eq:two-path-amplitude}
\end{equation} Counting the paths together rather than separately yields the nonadditive moment coefficient
\begin{equation}
 |A_P+B_P|^{2\alpha}-|A_P|^{2\alpha}-|B_P|^{2\alpha}
 \label{eq:two-path-coeff}
\end{equation}
at order $\lambda^{\alpha L}$. The complete connected entropy coefficients, with the normalization of the Pauli sum included, agree with the sum of these interference terms for the tested even rings. For the representative fractional indices below one, the first winding term is of order $\lambda^{\alpha L}$, except at half index, where it is of order $\lambda^L$. At index one the leading winding includes $\lambda^L\ln\lambda$, and above one it is of order $\lambda^L$ (appendix~\ref{app:fractional-winding}). The paths have compatible signs in the tests. At precisely half index the cancellation of fractional powers is more general: the exact overlap identity ensures an ordinary connected power series at the product-state point, and a connected support must wind around the entire ring to detect the circumference.

The lattice winding power identifies the interference mechanism, not the physical mass: the bare exchange parameter is not a continuum propagation factor. If the resummed paths couple to the lightest bulk particle, the corresponding positive continuum amplitudes are
\begin{equation}
 u_1\propto e^{-m_1 r},\qquad u_2\propto e^{-m_1(\ell-r)},
 \label{eq:continuum-path-amplitudes}
\end{equation}
with equal, slowly varying prefactors near the midpoint. The nonlinear moment then converts two paths of length $\ell/2$ into a contribution on the scale $e^{-\alpha x}$. With $z=m_1(r-\ell/2)$, their interference is proportional to
\begin{equation}
 (u_1+u_2)^{2\alpha}-u_1^{2\alpha}-u_2^{2\alpha}
 \ \propto\ e^{-\alpha x}\big[(2\cosh z)^{2\alpha}-2\cosh(2\alpha z)\big].
 \label{eq:midpoint-kernel}
\end{equation}
The integrated midpoint kernel is
\begin{equation}
 I_\alpha=\int_{-\infty}^{\infty}\!\dd z\,\big[(2\cosh z)^{2\alpha}-2\cosh(2\alpha z)\big]
 =2^{2\alpha}\sqrt{\pi}\,\frac{\Gamma(-\alpha)}{\Gamma(\tfrac12-\alpha)},\qquad 0<\alpha<1.
 \label{eq:midpoint-integral}
\end{equation}
The convergent midpoint integral for $0<\alpha<1$ changes sign at half index, where the compatible-sign interference vanishes identically and $I_\alpha=4\pi(\alpha-\tfrac12)+O((\alpha-\tfrac12)^2)$. Its divergence as $2/(1-\alpha)$ for $\alpha\to1^-$ signals a change of dominant propagation region. For $\alpha>1$, expanding the interference in the region $u_2\ll u_1$ gives a term $2\alpha u_1^{2\alpha-1}u_2\propto e^{-x+2(1-\alpha)m_1r}$. The endpoint region then favours the ordinary bulk scale rather than the midpoint scale. At $\alpha=1$ the Shannon limit must be taken separately ($Q_1=1$); the divergent midpoint integral alone does not determine the normalized Shannon asymptote, and logarithmic or algebraic dressing can occur. The kernel thus explains why two special indices arise without requiring a new particle of mass $\alpha m_1$. Equation~\eqref{eq:midpoint-integral} describes the propagation kernel, not the full SRE amplitude: the survival of its normalized weight in the continuum and the absence of competing lighter channels remain assumptions of the infrared interpretation.

\subsection{The exceptional half index}
The cancellation of the fractional contribution at half index suggests a further test of the winding mechanism: the R\'enyi derivative may reveal the channel that is absent from the entropy itself. If the fractional channel contributes $A_\alpha x^{p_\alpha}e^{-\alpha x}$ with a simple zero of its amplitude at half index, differentiating with respect to the index restores the term $A'_{1/2}x^{p_{1/2}}e^{-x/2}$. Derivatives of the power and the exponential vanish there because $A_{1/2}=0$. Provided differentiation commutes with the continuum limit, the R\'enyi derivative therefore probes a slower channel than the entropy in \eqref{eq:magnetic-leading}. With $a_P=|\langle\Omega|P|\Omega\rangle|$, the derivative of the complete SRE is exactly
\begin{equation}
 \left.\partial_\alpha M_\alpha\right|_{1/2}=2M_{1/2}
 +4\frac{\sum_P a_P\ln a_P}{\sum_P a_P}.
 \label{eq:half-derivative}
\end{equation}
Zero expectation values contribute zero in the numerator. The step derivative $K(L,x)=\left.\partial_\alpha D_\alpha(L,x)\right|_{1/2}$ can therefore be evaluated directly, without finite differences in $\alpha$. On the $(9,18)$ ring pair, the endpoint rates of $K$ and $D_{1/2}$ over $8\leq x\leq20$ are $0.468$ and $0.731$, respectively; the derivative decays more slowly at every tested size. These rates are measured after the full Pauli-moment normalization, not from a selected subset of strings.

The derivative also tests the dependence of the fractional channel on the index. If its amplitude varies linearly near half index and its algebraic dressing varies slowly, the fractional propagation mechanism suggests
\begin{equation}
 D_{1/2+\delta}(L,x)-D_{1/2}(L,x)\simeq \delta K(L,x)e^{-\delta x}.
 \label{eq:derivative-channel-test}
\end{equation}
The approximation retains the predicted exponential dependence on $\delta$, beyond the first-order Taylor expansion. For $\delta=\pm0.025$ the ratio of the two sides differs from unity by at most $4.2\%$ on the $(9,18)$ pair over $8\leq x\leq20$, without fitting a rate or amplitude. More generally, over $12\leq x\leq20$ the differences $R[D_\alpha-D_{1/2}]-R[K]$ on this pair are $-0.2474$ and $-0.1211$ at $\alpha=1/4$ and $3/8$, close to $\alpha-1/2$. This tests the index dependence of the fractional channel without imposing an absolute rate on $K$.

\subsection{Numerical infrared rates}
Near half index, a small fractional amplitude can leave the direct step dominated by a competing contribution. We therefore compare the direct and subtracted steps
\begin{equation}
 \begin{aligned}
 Y_\alpha^{\rm dir}(L,x)&=D_\alpha(L,x),\\
 Y_\alpha^{\rm sub}(L,x)&=D_\alpha(L,x)-D_{1/2}(L,x).
 \end{aligned}
 \label{eq:rate-step-choices}
\end{equation}
The subtracted step suppresses the contribution surviving at half index but is not an exact projection onto a continuum channel. Farther above half index the subtraction can itself introduce a dominant slower decay, particularly when the generic rate exceeds the half-index rate. The two estimators are compared systematically in appendix~\ref{app:renyi-ir-numerics}.

\begin{figure}[!htbp]
 \centering
 \includegraphics[width=0.86\textwidth]{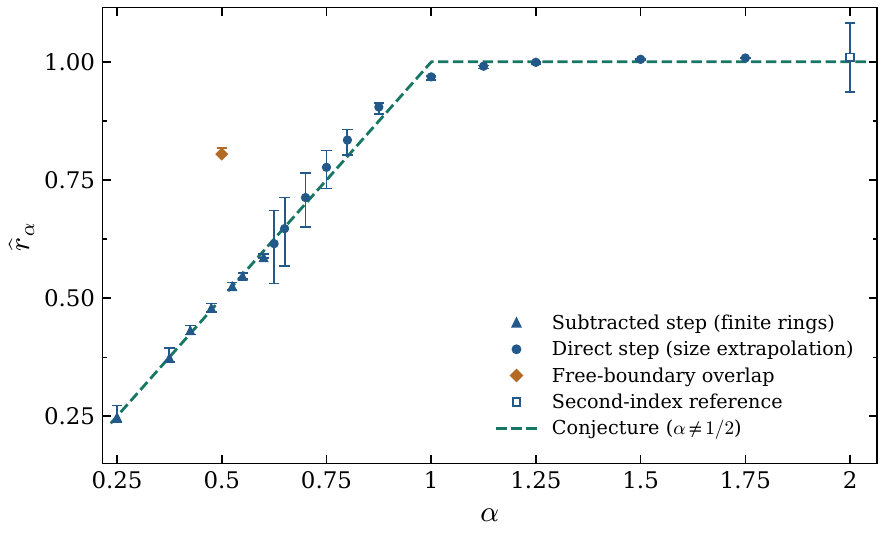}
 \caption{R\'enyi-index dependence of the magnetic infrared decay. Triangles: reference-aligned rates \eqref{eq:aligned-rate} of the subtracted step on the largest available rings ($L=9$ or 10). Circles: quadratic $1/L$ extrapolations of the relative direct-step rates. Both use the window $16\leq x\leq20$; bars span the size, window and cutoff sensitivity for triangles and the six extrapolation prescriptions, windows and available cutoffs for circles. The diamond is the dedicated half-index free-boundary overlap rate with the spread of two extrapolations. The open square shows the independently estimated second-index reference and its six-prescription spread, a common calibration uncertainty not included in the other generic-index bars. Some bars are smaller than the symbols. These ranges are sensitivities, not confidence intervals or bounds on continuum error. The dashed curve is the unfitted conjecture $\min(\alpha,1)$, excluding half index. Representative indices are shown.}
 \label{fig:renyi-ir}
\end{figure}

For generic indices, we reduce correlated lattice corrections by comparing rates on the same rings and window, using $Y_\alpha$ to denote the selected step in the reference-aligned estimate
\begin{equation}
 \widehat r_\alpha=r_2^{\rm ref}+R[Y_\alpha]-R[D_2],\qquad r_2^{\rm ref}=1.00948,
 \label{eq:aligned-rate}
\end{equation}
where the reference is obtained from the independent second-index extrapolation, not set equal to one. In figure~\ref{fig:renyi-ir} we use $Y_\alpha=Y_\alpha^{\rm sub}$ on the largest available rings below half index and up to $\alpha=0.6$ above it, where the derivative test supports subtraction. For higher indices we instead use $Y_\alpha=Y_\alpha^{\rm dir}$ and extrapolate the relative rates quadratically in $1/L$. The switch at $0.6$ is a numerical choice, not a physical threshold. At half index we use the dedicated free-boundary overlap analysis underlying \eqref{eq:magnetic-leading}, rather than re-estimating the rate from the smaller generic-index scan. The free-boundary rate lies between $0.80464$ and $0.81757$ for the two extrapolations (appendix~\ref{app:renyi-ir-numerics}). The generic estimates follow a fractional branch below one and become nearly index-independent above it, while the half-index value remains distinct. The finite-ring subtraction data at low indices test the mechanism but do not establish a continuum intercept.

\FloatBarrier
\subsection{Infrared rate conjecture}
Together the winding calculation, propagation mechanism and numerical rates motivate the conjecture for the leading exponential rate (in units of $m_1$)
\begin{equation}
 r_\alpha\stackrel{?}{=}
 \begin{cases}
 \alpha,&0<\alpha<1,\quad\alpha\ne\tfrac12,\\
 \cos(\pi/5),&\alpha=\tfrac12,\\
 1,&\alpha\geq1.
 \end{cases}
 \label{eq:renyi-rate-conjecture}
\end{equation}
The conjecture presumes the existence of the corresponding scaling functions and nonzero leading amplitudes, allowing algebraic prefactors. The relative-rate and derivative tests support the index dependence, but the absolute fractional continuum rates, particularly below half index, remain less precisely determined. Even for the largest ring pair in the far-infrared scan, $g\simeq0.57$ at $x=20$; comparing relative rates reduces but does not eliminate this departure from the continuum scaling regime. In particular, the numerical results cannot exclude a sufficiently weak additional channel. Subject to these qualifications, the limits $x\to\infty$ and $\alpha\to1/2$ do not commute for the effective rate: taking the infrared limit first gives $1/2$ as $\alpha\to1/2$, whereas taking the index limit first gives the boundary mass ratio $\cos(\pi/5)$. Half index is thus a candidate exceptional spectroscopic point where a nonlinear winding contribution disappears and a genuine localized boundary excitation becomes visible.

\FloatBarrier

\section{Conclusions and outlook}
\label{sec:conclusions}

The massive scaling functions of static quantum magic admit a boundary formulation. For integer $\alpha\geq2$, the Pauli moment selects a boundary of the folded replica theory, giving the $g$-function ratio in \eqref{eq:magic-g}. At half index the exact ferromagnetic Ising correspondence gives $2\ln g_++2\ln g_f$. Even in a homogeneous periodic system, magic thus probes boundary data beyond the bulk scattering matrix.

The thermal Ising theory demonstrates the role of the replica boundary. The exact half-index crossover $-\ln(1+e^{-x})$ increases monotonically towards zero, whereas the second-index crossover changes sign and develops a positive maximum near $x\simeq1.1$--$1.2$. Perturbative resummation and independent complete Pauli sums yield closely agreeing reconstructions. The candidate boundary CPT curvature constrains the ultraviolet behaviour. The reconstructed second-index decay is consistent with the bulk scale, as at half index but with opposite sign: the half-index amplitude is exactly $-1$, while the second-index amplitude of two remains conjectural. Changing the R\'enyi index therefore qualitatively changes the universal crossover without changing the free Majorana bulk theory.

In the magnetic theory the aligned fixed-boundary overlap agrees with the minimal integrable $g$-function throughout the crossover, without fitting the mass scale. Perturbative resummation and direct periodic-chain overlaps provide closely agreeing estimates of the free-boundary contribution without an assumed reflection amplitude. The competition between the two boundary contributions produces a positive maximum near $0.045$ at $x\simeq3.28$, unlike the monotonic thermal result at the same index. The ultraviolet spin response follows from boundary conformal perturbation theory. In both theories the agreement of the reconstruction methods does not remove their shared continuum extrapolation uncertainty.

Most strikingly, the magnetic theory provides evidence for a localized free-boundary excitation below the lightest bulk mass. The physical strip spectrum, the dilute $A_3$ fusion argument and the periodic-chain overlap decay support the conjecture $\epsilon_b=m_2/2=m_1\cos(\pi/5)$, while the lighter $m_1/2$ candidate is disfavoured. With a unique boundary vacuum and an isolated nondegenerate lowest level, the predicted leading correction is $\Phi_{1/2}^{E_8}(x)\sim2e^{-x\cos(\pi/5)}$, conditional on the boundary identification and mass conjecture. The direct infrared reconstruction supports this decay law without imposing it, but does not establish the limiting amplitude. All eight bulk masses enter the minimal fixed contribution; the full subleading coefficients and higher free-boundary levels remain unresolved. In particular, if $2\epsilon_b=m_2$, a boundary harmonic and a bulk particle share the same exponential scale.

The dependence on the R\'enyi index reveals a further origin of subgap exponential scales, distinct from physical boundary excitations. Connected winding expansions and complete Pauli-sum calculations motivate a leading decay scale $\alpha m_1$ for generic indices below one and $m_1$ at and above one. At half index the fractional winding mechanism cancels, while the R\'enyi derivative retains a slower decay. These results suggest a noncommutativity of the infrared and R\'enyi-index limits and identify half index as a candidate exceptional spectroscopic point. Establishing the precise continuum rate law, particularly below half index, remains an open problem.

These results complement the spectral information obtained from interval R\'enyi entanglement, whose twist-field channels can already resolve one-particle bulk scales \cite{CastroAlvaredo:2017E8Renyi}. Nonstandard infrared decay scales can also emerge through analytic continuation of twist-field correlation functions \cite{BlondeauFournier:2016Negativity,CastroAlvaredo:2026TwistAgain}, raising the question of whether the exceptional half-index behaviour found here admits a related twist-field interpretation. The distinctive feature of magic is the different spectral channel selected by the Pauli boundary, including the possibility of subgap localized excitations. Its basis dependence is therefore a means of accessing boundary information, rather than merely a limitation of the observable.

Open problems are to determine the massive thermal replica boundary, establish the magnetic free-boundary reflection amplitudes and localized spectrum, determine the continuum weight and algebraic dressing of fractional winding contributions, and investigate how changing the measurement algebra selects different continuum boundaries. These would clarify how magic probes spectral information selected jointly by the state and the measurement algebra.

\acknowledgments
The author thanks Olalla A. Castro-Alvaredo for an interesting discussion on the possible connection with twist-field analytic continuation.
M.A.R. acknowledges partial support from CNPq and FAPERJ\newline (grant number E-26/210.062/2023).

\paragraph{AI-use disclosure.} ChatGPT (OpenAI) was used to assist with mathematical exploration, the development of computational scripts, numerical analysis, literature review, and preparation and revision of the manuscript. Responsibility for checking the calculations, interpreting the results and approving the final text rests with the author.

\appendix

\section{Connected winding expansions and thermal resummation}
\label{app:winding}

\subsection{Connected support and winding coefficients}
\label{subsec:coefficients}

Assign distinct couplings $\lambda_j$ to the bonds and expand around the nondegenerate product state. For integer $\alpha\geq2$, the coefficients can be treated as formal Taylor series. The Pauli sum factorizes on tensor products, so $M_\alpha$ is additive. By the linked-cluster principle \cite{Gelfand:1990Clusters} and its formulation for stabilizer R\'enyi entropies \cite{Rajabpour:2026ThermodynamicMagic} (see supplemental section~I therein), every monomial of its expansion has connected bond support. On a ring this is either an open interval or the full cycle.

Let $M^{\rm O}_\alpha(k,\lambda)$ be the SRE of an isolated open chain of $k$ sites. Define its irreducible interval contribution by subtracting the contributions of all proper subintervals,
\begin{align}
 W_\alpha(k,\lambda)&=M^{\rm O}_\alpha(k,\lambda)
 -\sum_{j=2}^{k-1}(k-j+1)W_\alpha(j,\lambda)\nonumber\\
 &=M^{\rm O}_\alpha(k,\lambda)-2M^{\rm O}_\alpha(k-1,\lambda)
 +M^{\rm O}_\alpha(k-2,\lambda),
 \label{eq:interval-weight}
\end{align}
Here $M^{\rm O}_\alpha(0)=M^{\rm O}_\alpha(1)=0$; the factor $k-j+1$ counts interval embeddings. Thus $s_\alpha=\sum_{k\geq2}W_\alpha(k,\lambda)$ coefficient by coefficient.

On an open chain the sign of any bond can be reversed by a product of on-site $Z$ matrices on one side of that bond. These are Clifford transformations, so the SRE is even in each individual coupling. A monomial contributing to $W_\alpha(k,\lambda)$ uses all $k-1$ bonds at least twice and hence starts at order $2(k-1)$. On a ring, conjugation by $Z_j$ reverses the signs of the two bonds incident on site $j$. For any invariant monomial, the bond exponents must therefore have the same parity around the circle. An odd-parity monomial has support on every bond and has total order at least $L$. An even-parity monomial that uses every bond starts at order $2L$.

For $L\geq3$, each interval with at most $L$ sites has $L$ embeddings in the ring (the $L$-site interval omits one of the bonds). Denote by $W_\alpha^{\circ}(L,\lambda)$ the contribution with support on the full cycle. The exact support decomposition reads
\begin{align}
 M_\alpha(L,\lambda)&=L\sum_{k=2}^L W_\alpha(k,\lambda)+W_\alpha^{\circ}(L,\lambda),\\
 \delta M_\alpha(L,\lambda)&=W_\alpha^{\circ}(L,\lambda)-L\sum_{k=L+1}^{\infty}W_\alpha(k,\lambda).
 \label{eq:winding-decomposition}
\end{align}
The last term begins at order $2L$. Hence below order $2L$ the finite-size remainder consists entirely of odd-parity winding monomials. In particular, $[\lambda^n]\delta M_\alpha=0$ for $n<L$, where $[\lambda^n]$ denotes extraction of a Taylor coefficient. This explains why a bulk expansion to any fixed order misses the finite-size crossover when $L$ is taken large.

Define the central binomial coefficients
\begin{equation}
 C_n=4^{-n}\binom{2n}{n},\qquad C_0=1.
 \label{eq:central-binomial}
\end{equation}
The first two physical winding coefficients for integer $\alpha\geq2$ and $L\geq3$ are
\begin{align}
 [\lambda^L]\delta M_\alpha
 &=\frac{\alpha}{\alpha-1}(1-2C_L),\\
 [\lambda^{L+2}]\delta M_\alpha
 &=-\frac{\alpha L}{(\alpha-1)(L+2)}C_{L+1}
 -\left[\frac{\alpha(2\alpha-1)}{16(\alpha-1)}+\frac12\delta_{\alpha,2}\right]C_{L-1}.
 \label{eq:leading-full-windings}
\end{align}
Here $\delta_{\alpha,2}$ is the Kronecker delta.

The following derivations and appendix~\ref{app:code} derive these coefficients using intermediate normalization and the replica-code constraint \cite{Rajabpour:2026ThermodynamicMagic}. The minimum nonzero codeword weight is four, so the first Pauli-sector winding contribution occurs when a bond is visited three times, at order $\lambda^{L+2}$. Both coefficients were checked by exact rational arithmetic for $L=3,4,5$ and $\alpha=2,3,4$ (appendix~\ref{app:numerics}).

For the independent formal-series checks, the interval weight \eqref{eq:interval-weight} telescopes to
\begin{equation*}
 M_\alpha^{\rm O}(L)=\sum_{k=2}^L(L-k+1)W_\alpha(k).
\end{equation*}
At order $2n$ only intervals of at most $n+1$ sites contribute, giving the bulk extraction rule
\begin{equation}
 [\lambda^{2n}]s_\alpha=[\lambda^{2n}](M_\alpha^{\rm O}(n+1)-M_\alpha^{\rm O}(n)),
 \label{eq:open-coefficient-extraction}
\end{equation}
with the coupling held fixed in both open-chain entropies.

\subsection{Free-boundary overlap and winding resummation}
\label{subsec:normalization}

For the perturbative calculation we choose intermediate normalization, with the coefficient of the unperturbed product state fixed to one. Using the free overlap $G_f$ in \eqref{eq:half-overlaps}, define
\begin{equation}
 \ket{\widetilde\Omega_L}=G_f^{-1}\ket{\Omega_L},\qquad
 \langle\mathbf 0|\widetilde\Omega_L\rangle=1,\qquad
 \mathcal N(L,\lambda)=\langle\widetilde\Omega_L|\widetilde\Omega_L\rangle=G_f^{-2}.
 \label{eq:intermediate-norm}
\end{equation}
The unnormalized Pauli moment is
\begin{equation}
 R_\alpha(L,\lambda)=2^{-L}\sum_{P\in\Pauli}
 |\langle\widetilde\Omega_L|P|\widetilde\Omega_L\rangle|^{2\alpha}.
 \label{eq:Ralpha}
\end{equation}
Since $Q_\alpha=R_\alpha/\mathcal N^{2\alpha}$, the physical SRE is
\begin{equation}
 M_\alpha=\frac{2\alpha}{\alpha-1}\ln\mathcal N
 -\frac{1}{\alpha-1}\ln R_\alpha .
 \label{eq:split-alpha}
\end{equation}
The two terms are bookkeeping quantities: their separation depends on the choice of reference state, whereas the SRE does not. It is exact for any real $\alpha>0$, $\alpha\ne1$. The formal winding expansion of the second term is used here for integer $\alpha\geq2$. Both logarithms are additive on disconnected components and invariant under the bond-sign transformations above (the reference state is unchanged up to phase). Therefore the support and parity arguments apply to each sector separately.

Here $\delta\ln\mathcal N$ and $\delta\ln R_\alpha$ denote the corresponding logarithms after subtracting their thermodynamic extensive parts.

The normalization coefficients, derived from the exact Ising solution in appendix~\ref{subsec:thermal-resummation}, are
\begin{align}
 [\lambda^L]\,4\delta\ln\mathcal N&=2-4C_L,\\
 [\lambda^{L+2}]\,4\delta\ln\mathcal N&=-\frac{2L}{L+2}C_{L+1}.
 \label{eq:leading-norm-windings}
\end{align}
The corresponding Pauli coefficients are
\begin{align}
 [\lambda^L]\delta\ln R_\alpha&=0,\\
 [\lambda^{L+2}]\delta\ln R_\alpha&=
 \left[\frac{\alpha(2\alpha-1)}{16}+\frac12\delta_{\alpha,2}\right]C_{L-1}.
 \label{eq:leading-pauli-windings}
\end{align}
Here $\delta_{\alpha,2}$ is the Kronecker delta. Substitution in \eqref{eq:split-alpha} gives the physical coefficients \eqref{eq:leading-full-windings}.

The ground state connected to $\ket{\mathbf 0}$ belongs to the even spin-parity sector. The Jordan--Wigner fermions then have antiperiodic boundary conditions, with Neveu--Schwarz (NS) momenta
\begin{equation}
 k_j=\frac{(2j+1)\pi}{L},\qquad j=0,\ldots,L-1.
 \label{eq:NS-grid}
\end{equation}

\label{subsec:thermal-resummation}

Introduce the Bogoliubov angle $\vartheta_k$ by $\cos\vartheta_k=(1-\lambda\cos k)/E(k)$. In the intermediate normalization of \eqref{eq:intermediate-norm}, the norm is the inverse squared vacuum component of the normalized Bogoliubov ground state. Each pair of momenta contributes one factor of $\cos^{-2}(\vartheta_k/2)$; the sum over all NS momenta therefore gives
\begin{equation}
 \ln\mathcal N=-\frac12\sum_{k\in\mathrm{NS}}
 \ln\left(\frac{1+\cos\vartheta_k}{2}\right).
 \label{eq:bog-norm}
\end{equation}
Any self-conjugate unoccupied mode in this phase has unit vacuum factor. 

Set $z_+=\lambda e^{ik}$, $z_-=\lambda e^{-ik}$ and $a_\pm=\sqrt{1-z_\pm}$, with the branch analytic at zero. Then $E(k)=a_+a_-$, and the negative logarithm in \eqref{eq:bog-norm} is
\begin{equation}
 F(z_+,z_-)=\ln\frac{4a_+a_-}{(a_++a_-)^2}.
 \label{eq:norm-integrand}
\end{equation}
In terms of the coefficients $C_n$ defined in \eqref{eq:central-binomial}, the exact Taylor expansion over nonnegative integers $p,q$ is
\begin{equation}
 F(z_+,z_-)=\sum_{p+q>0}\frac{C_pC_q}{p+q}z_+^p z_-^q
 +\frac12\ln(1-z_+)+\frac12\ln(1-z_-).
 \label{eq:bivariate-norm}
\end{equation}
To see this, apply $z_+\partial_{z_+}+z_-\partial_{z_-}$ to $-2\ln[(a_++a_-)/2]$. The result is $(a_+a_-)^{-1}-1$, whose expansion follows from $(1-z)^{-1/2}=\sum_{n\geq0}C_nz^n$. Integration in the common radial variable and the vanishing constant at $z_\pm=0$ give the first term of \eqref{eq:bivariate-norm}. The remaining terms come from $\ln(a_+a_-)$.

The thermodynamic integral selects $p=q$, while the finite sum obeys
\begin{equation}
 \frac1L\sum_{k\in\mathrm{NS}}e^{ik(p-q)}=
 \begin{cases}(-1)^w,&p-q=wL,\\0,&p-q\notin L\mathbb Z.\end{cases}
 \label{eq:momentum-winding}
\end{equation}
Thus $w\ne0$ measures the winding number, and the common part $q$ of the two powers measures the additional perturbative dressing. Combining the positive and negative windings, and summing the logarithmic terms, yields
\begin{equation}
 4\delta\ln\mathcal N=2\ln(1+\lambda^L)
 +4L\sum_{w=1}^\infty(-1)^w\sum_{q=0}^\infty
 \frac{C_{wL+q}C_q}{wL+2q}\lambda^{wL+2q}.
 \label{eq:all-order-winding}
\end{equation}
The sum converges for $0\leq\lambda<1$ and gives \eqref{eq:leading-norm-windings} at $w=1$, $q=0,1$. At fixed $\lambda<1$ the $w=1$ double-series term behaves as $-4\lambda^L/\sqrt{\pi L(1-\lambda^2)}$, using $C_{L+q}\sim(\pi L)^{-1/2}$ and $\sum_q C_q\lambda^{2q}=(1-\lambda^2)^{-1/2}$. Its divergent prefactor prevents a uniform extrapolation to criticality.
For fixed $x>0$ with $\lambda=e^{-x/L}$, use $C_n\sim 1/\sqrt{\pi n}$. The inner sum of \eqref{eq:all-order-winding} becomes a Riemann integral in $u=q/L$:
\begin{equation}
 4L\sum_{q=0}^\infty\frac{C_{wL+q}C_q}{wL+2q}e^{-x(wL+2q)/L}
 \longrightarrow\frac4\pi\int_0^\infty
 \frac{e^{-x(w+2u)}\,\dd u}{(w+2u)\sqrt{u(w+u)}}.
 \label{eq:winding-integral}
\end{equation}
The lower endpoint is integrable; the $q=0$ term itself vanishes in this limit. Set $u=w(\cosh\theta-1)/2$; the right hand side becomes
\begin{equation}
 \frac4{\pi w}\int_0^\infty\frac{e^{-wx\cosh\theta}}{\cosh\theta}\,\dd\theta
 =\frac4\pi\int_x^\infty K_0(wy)\,\dd y,
 \label{eq:winding-bessel}
\end{equation}
Here $K_0$ is the modified Bessel function. Summing the logarithmic series and using $\ln\mathcal N=-2\ln G_f$ gives directly
\[
 \ln g_f(x)=-\frac14\ln(1+e^{-x})+\frac{1}{2\pi}\int_0^\infty\frac{\ln(1+e^{-x\cosh\theta})}{\cosh\theta}\,\dd\theta.
\]
The interchange of the winding sum and scaling limit in \eqref{eq:winding-integral} can be justified at every fixed $x>0$. The central binomial coefficients obey $C_q\leq A/\sqrt{q+1}$ with a numerical constant $A$. For $q\geq1$ the absolute value of the summand (including the factor $4L$) is bounded by
\begin{equation}
 \frac{4A^2 e^{-wx}}{L}\frac{e^{-2xq/L}}{(w+2q/L)\sqrt{(q/L)(w+q/L)}}.
\end{equation}
The corresponding function of $u=q/L$ is positive, decreasing, integrable at zero and exponentially decreasing at infinity. Its Riemann sum is bounded by its integral; the same bound permits cutting off an arbitrarily small neighbourhood of zero before taking the Riemann limit. Dropping $e^{-2xu}$ gives an integral equal to $\pi/(2w)$. The $q=0$ term is bounded by a constant times $e^{-wx}/(w^{3/2}\sqrt L)$. Thus the entire contribution at fixed $w$ is bounded by a summable multiple of $e^{-wx}/w$, uniformly in $L$. This justifies the free-boundary resummation at $x>0$. Its continuous endpoint $x=0$ follows from the integral expression, and agrees with direct critical finite-volume evaluation of \eqref{eq:bog-norm}; at criticality the momentum integrand has only a finite cusp and the midpoint sum has no order-one remainder. This argument does not provide a uniform bound for the full Pauli sector.

This recovers \eqref{eq:thermal-free-g}, with the free boundary identified by its ultraviolet degeneracy and by the equal-amplitude reference state in the order-parameter basis \cite{Dorey:2004g,Chatterjee:1996Boundary}.

\paragraph{Half-index benchmark.} For an even periodic ring in the even spin-parity sector, the duality relation $G_+(L,\lambda)=2^{-1/2}G_f(L,\lambda^{-1})$ and the finite-ring product of \cite{Khasseh:2026Crossovers} give
\begin{equation}
 M_{1/2}(L,\lambda)=2\sum_{k>0}\ln\frac{E(k)+1+\lambda}{2E(k)},
 \label{eq:half-momentum}
\end{equation}
where $k>0$ denotes the positive NS momenta. Its bulk-subtracted scaling limit is \eqref{eq:thermal-half-crossover}. Combining this known crossover with \eqref{eq:thermal-free-g} via \eqref{eq:half-g} gives the fixed $g$-function with the opposite sign of the rapidity integral (the two expressions in \cite[appendix B]{Dorey:2004g} have interchanged boundary labels, as discussed in section~\ref{sec:thermal}). The two integrals cancel only in the full half-index entropy.

\subsection{Local bond parity and the first winding monomials}
\label{app:winding-parity}

We derive \eqref{eq:leading-pauli-windings} using the character expansion \eqref{eq:code-correlations}. Retain distinct couplings $\lambda_j$ on all bonds. For a finite set $A$ of sites in a single copy define the intermediate-normalized spin component
\begin{equation}
 F_A=\frac{\langle\mathbf0|\prod_{j\in A}X_j|\Omega_L\rangle}{G_f}.
 \label{eq:component-F}
\end{equation}
Conjugating the Hamiltonian by $Z_j$ reverses the two incident couplings. It also reverses the sign of $F_A$ if and only if $j\in A$. Therefore for each Taylor monomial in $F_A$ the sum of bond multiplicities incident at $j$ is odd for $j\in A$ and even otherwise. In particular, the graph of that monomial has degree at least one at each insertion. This argument requires only the covariance of the analytic ground state near the product state, not the free-fermion solution.

A term of \eqref{eq:code-correlations} chooses one word $\mathbf c_j$ at each site and gives the product of $F_{A_a}$ over the folded copies, where $A_a=\{j:c_{j,a}=1\}$. The sum of graph degrees over all copies at site $j$ is at least the Hamming weight $|\mathbf c_j|$, and every nonzero word has weight at least four. Also each $F_{A_a}$ vanishes for odd $|A_a|$ by the global Ising spin-flip symmetry. The parity of the total bond multiplicities is uniform on the ring because all codewords have even weight. At total order $L$, an odd winding uses every bond exactly once and has degree two at all sites. All selected words must then be zero, and this term is simply one, with no Taylor coefficient at nonzero order. Thus the winding coefficient of $R_\alpha$ at order $L$ vanishes. No winding monomials at lower order can enter its logarithm.

At order $L+2<2L$, one bond has multiplicity three and all others have multiplicity one. Only the two endpoints of that bond have degree four; all other sites have degree two. A nontrivial selection must therefore use the same weight-four word at both endpoints, since each copy has even spin parity. The four active copies each contain the two-spin component along one of the two paths joining the endpoints. Exactly one copy uses the complementary path of length $L-1$, while the other three use the single bond of length one. To justify the path coefficients, expand the symbol \eqref{eq:pairing-symbol} in the variables $z_+,z_-$ of \eqref{eq:bivariate-norm}. At $z_-=0$ the expression reduces to
\begin{equation}
 \frac{1-\sqrt{1-z_+}}{1+\sqrt{1-z_+}}
 =\sum_{r=1}^\infty \frac{C_r}{r+1} z_+^r.
 \label{eq:catalan-amplitude}
\end{equation}
Consequently $k_r=(C_r/(r+1))\lambda^r+O(\lambda^{r+2})$ on the infinite line. The leading monomial supported on any simple path of $r$ bonds has exactly this coefficient: all its bonds occur once, and setting all other couplings to zero leaves the isolated open path. The finite-ring pair amplitude has the complementary path with a positive image sign, as in \eqref{eq:pairing-images}. The four-copy winding weight for a fixed distinguished bond is thus $4(\lambda/4)^3(C_{L-1}/L)\lambda^{L-1}$, multiplied by $N_4(\alpha)$. Summing over the $L$ choices of that bond gives
\begin{equation}
 [\lambda^{L+2}]\delta\ln R_\alpha=\frac{N_4(\alpha)}{16}C_{L-1}.
 \label{eq:word-count-coefficient}
\end{equation}
We used the fact that nonwinding terms below order $2L$ cancel from the bulk subtraction, and that products of lower-order contributions in $\ln R_\alpha$ cannot have odd total bond parity unless at least one constituent already winds. Substitution of \eqref{eq:number-weight-four} proves \eqref{eq:leading-pauli-windings}, including its special term for $\alpha=2$.

\subsection{Fractional winding in the magnetic exchange expansion}
\label{app:fractional-winding}

We expand \eqref{eq:tilted-bond} about its gapped product state in intermediate normalization. The ordinary ground-state coefficients are obtained by solving the projected Schr\"odinger recursion order by order; the Pauli expectations are evaluated in the original axes. For noninteger $\alpha$, an expectation with first nonzero coefficient at order $k$ generates powers starting at $\lambda^{2\alpha k}$, and the logarithm of the normalized Pauli moment generates the connected generalized series. At index one, $M_1=-2^{-L}\sum_P a_P^2\ln a_P^2$ generates logarithmic terms. For open intervals the connected weights are $W_N=M_\alpha^{\rm open}(N)-2M_\alpha^{\rm open}(N-1)+M_\alpha^{\rm open}(N-2)$, with the empty interval assigned zero entropy. Subtracting these local contributions isolates the periodic winding terms; the same-coupling step cancels the extensive contribution directly.

To see the origin of the fractional power, assign an independent exchange variable to each bond. Reality implies that a Pauli string with an odd number of $Y$ operators has zero expectation. For an even set of $Y$ sites, label edges by the parity of the accumulated number of these sites, partitioning the ring into two complementary edge sets $E$ and $E^c$. Cutting an edge of each type produces a disconnected component containing an odd number of $Y$ sites. Factorization and reality then force its expectation to vanish. Analyticity about the product state implies that each surviving Taylor monomial contains all edges of $E$ or all edges of $E^c$. When both have $L/2$ edges, the leading amplitude is $A_P+B_P$; each individual coefficient can be computed by cutting a bond outside the corresponding edge set. At order $\lambda^{\alpha L}$, the tied-path contribution to the connected entropy is the sum of \eqref{eq:two-path-coeff} divided by $(1-\alpha)\,2^LQ_\alpha(0)$; for the step the coefficient is twice this value. This accounts for the complete product-state moment normalization at the leading fractional order. The compatible signs of the tested path amplitudes give negative interference below half index and positive interference above it, for $\alpha<1$. The exact half-index identity gives analyticity and excludes fractional winding even beyond the tied-path argument.

We compute the exchange-series wave functions through order 12 at $g=1$ for periodic lengths $3$--$8,10,12$ and open lengths $1$--$8$. Generalized coefficients of the complete Pauli sum are evaluated for $\alpha=1/4,3/8,1/2,5/8,3/4,7/8,1,3/2,2,3,4$. For even base lengths 4 and 6 the first step powers are those stated in section~\ref{subsec:fractional-winding}; the open-cluster and independently cut-path comparison for $L=4,6,8$ at $g=0.5,1,2,4$ reproduces the fractional coefficients with maximum absolute discrepancy $4.44\times10^{-14}$. For example, at $g=1$, $L=6$ the step coefficients at $\alpha=1/4,3/8,5/8,3/4,7/8$ are $-0.083427$, $-0.021456$, $0.007698$, $0.011422$ and $0.017496$, respectively. These numerical perturbative checks establish the mechanism on finite lattices, not its uniform continuation to the scaling limit.

For the continuum kernel \eqref{eq:midpoint-integral}, set $t=e^{2z}$. The integral becomes $\tfrac12\int_0^\infty t^{-\alpha-1}[(1+t)^{2\alpha}-1-t^{2\alpha}]\dd t$. Splitting at $t=1$ makes the two endpoint subtractions explicit: the remaining convergent integral for $0<\alpha<1$ equals the analytically continued beta integral $\tfrac12 B(-\alpha,-\alpha)$. The gamma duplication identity gives \eqref{eq:midpoint-integral}, including its removable zero at half index. The normalization issue can also be expressed directly at half index. For compatible-sign amplitudes $u_1,u_2\geq0$, the derivative of the interference numerator is
\begin{equation*}
 \left.\partial_\alpha[(u_1+u_2)^{2\alpha}-u_1^{2\alpha}-u_2^{2\alpha}]\right|_{1/2}
 =2(u_1+u_2)\,h\left(\frac{u_1}{u_1+u_2}\right),
 \quad h(t)=-t\ln t-(1-t)\ln(1-t).
\end{equation*}
It is nonnegative, vanishing if either path is absent. This identifies the positive interference weight in the half-index derivative. Nonvanishing of this weight after dividing by the extensive full moment in the continuum, and control of the other channels, are not established by the kernel identity alone.

\section{Exact replica-code representation and pair amplitudes}
\label{app:code}

\subsection{Replica-code boundary and its Hamming specialization}
\label{subsec:code}

To treat the Pauli sector, it is useful to express the folded boundary of section~\ref{subsec:replica} directly in the order-parameter basis. We first give a representation valid for all integer $\alpha\geq2$, which explains the coefficient counting in appendix~\ref{subsec:coefficients}. The specialization to $\alpha=2$ gives the extended Hamming code.

A useful distinction concerns the parity of the replica index. Let $A=X^{\otimes2\alpha}$ and $B=Z^{\otimes2\alpha}$ at one site. Since $A$ and $B$ commute and square to the identity, the relation $Y^{\otimes2\alpha}=(-1)^\alpha AB$ gives
\begin{equation}
 \Omega_\alpha=\tfrac12(1+A+B+(-1)^\alpha AB).
 \label{eq:replica-parity}
\end{equation}
For even $\alpha$ this is twice the projector onto $A=B=1$; for odd $\alpha$ it is a Hermitian involution. In the order-parameter basis the tensor entries are nevertheless nonnegative, as shown below.

Let $n=2\alpha$ denote the number of copies before folding, and let $\mathbf s,\mathbf t\in\{\pm1\}^n$ be the incoming and outgoing $X$-basis configurations at a site. By \eqref{eq:replica-parity}, the same-copy tensor has matrix elements
\begin{equation}
 \langle\mathbf t|\Omega_\alpha|\mathbf s\rangle
 =\frac{1+\prod_a s_a}{2}\,\delta_{\mathbf t,\mathbf s}
 +\frac{1+(-1)^\alpha\prod_a s_a}{2}\,\delta_{\mathbf t,-\mathbf s}.
 \label{eq:x-basis-tensor}
\end{equation}
The parity sign distinguishes the two kinds of tensor entries; in this basis the allowed entries nevertheless have weight one for both even and odd $\alpha$. Write $s_a=(-1)^{u_a}$ and parameterize the outgoing bits by $\mathbf u+b\mathbf 1$, where $b\in\mathbb F_2$ (the binary field with arithmetic modulo two) and $\mathbf 1$ is the all-one vector of length $n$. The allowed configurations of the $2n=4\alpha$ folded spins form the binary linear code
\begin{equation}
 \mathcal C_\alpha=\left\{(\mathbf u,\mathbf u+b\mathbf1):
 \mathbf u\in\mathbb F_2^n,\ b\in\mathbb F_2,\ \sum_{a=1}^n u_a=\alpha b\ \bmod 2\right\}.
 \label{eq:general-code}
\end{equation}
For example, the sector $b=0$ requires even parity on $\mathbf u$ and identical incoming and outgoing configurations. The other sector reverses all the outgoing spins and imposes the parity dictated by the $Y$ term in the Pauli tensor. This form makes the normalization and the replica parity explicit.

The code has $2^n$ elements and dimension $n$. Its self-duality is verified below. For $b=0$, a word of weight $j$ in $\mathbf u$ gives weight $2j$ in the doubled codeword, with $j$ even. The $b=1$ words all have weight $n$. Thus the minimum nonzero weight is four, and the number of weight-four words is
\begin{equation}
 N_4(\alpha)=\binom{2\alpha}{2}+2^{2\alpha-1}\delta_{\alpha,2}.
 \label{eq:number-weight-four}
\end{equation}
For $\alpha=2$, the eight-spin code has dimension four, minimum distance four and weight enumerator $1+14z^4+z^8$, where $z$ is a formal variable counting the weight. It is the extended binary Hamming $[8,4,4]$ code, identified for the folded second-R\'enyi replica defect of the two-dimensional transverse-field Ising model in \cite{Rajabpour:2026ThermodynamicMagic} (see eq.~(11) and supplemental section~IV.B therein). Binary Lagrangian subspaces and code representations of Clifford tensor-power commutants are familiar from Clifford Schur--Weyl duality \cite{Gross:2021Clifford}; here the code fixes the microscopic constraints among the folded Ising copies and organizes the massive winding expansion in boundary correlation functions. The fourteen quartic boundary spin products will be responsible for the first nonzero winding coefficient of the fourth Pauli moment.

To turn \eqref{eq:x-basis-tensor} into a correlation-function expansion, let $\mathbf s$ now denote a full $X$-basis configuration of a single chain. The ground state can be taken strictly positive in this basis: the off-diagonal entries of \eqref{eq:tfi-hamiltonian} are the single-site flips of amplitude $-h$, and connect the full configuration space. The equal-amplitude reference state in this basis implies that
\begin{equation}
 \mathbb P_{f,L}(\mathbf s)=\frac{2^{-L/2}\langle\mathbf s|\Omega_L\rangle}{G_f}
 \label{eq:boundary-distribution}
\end{equation}
is a normalized probability distribution. It is a free-boundary Euclidean amplitude distribution, not the Born probability of $\mathbf s$. Denote averages over $4\alpha$ independent copies of this distribution by $\langle\cdot\rangle_{f^{\otimes4\alpha}}$. For a codeword $\mathbf c$, define its local spin product $\chi_{\mathbf c,j}=\prod_{a:c_a=1}s_{a,j}$, where $a$ labels the folded copies. By self-duality of the code, the indicator of allowed boundary bits has the character expansion $2^{2\alpha}\mathbf1_{\mathcal C_\alpha}=\sum_{\mathbf c\in\mathcal C_\alpha}\chi_{\mathbf c}$. Using this in the matrix element of the full defect, we obtain the exact lattice identity
\begin{equation}
 R_\alpha=\left\langle\prod_{j=1}^L
 \left(\sum_{\mathbf c\in\mathcal C_\alpha}\chi_{\mathbf c,j}\right)
 \right\rangle_{f^{\otimes4\alpha}}.
 \label{eq:code-correlations}
\end{equation}
The factor $2^{2\alpha}$ per site in the character expansion follows precisely from \eqref{eq:boundary-distribution} and the intermediate normalization; no additional extensive shift is needed. The identity holds at full boundary coupling. It is the starting point for the winding counting in appendix~\ref{app:winding}.

With $n=2\alpha$ copies before folding, for $(\mathbf u,\mathbf u+b\mathbf1)$ and $(\mathbf v,\mathbf v+d\mathbf1)$ satisfying \eqref{eq:general-code}, their binary dot product is
\begin{equation}
 d\sum_a u_a+b\sum_a v_a+n b d
 =\alpha b d+\alpha b d+2\alpha b d=0\pmod2.
\end{equation}
Since the dimension is half the length, the code equals its dual. The standard finite Fourier identity for a binary subspace $\mathcal C\subset\mathbb F_2^{2n}$ is $\sum_{\mathbf c\in\mathcal C^\perp}(-1)^{\mathbf c\cdot\mathbf v}=|\mathcal C^\perp|\,\mathbf1_{\mathcal C}(\mathbf v)$. Here $\mathcal C^\perp$ is the dual code under the binary dot product, $|\mathcal C^\perp|=2^n$, and $\mathbf1_{\mathcal C}$ is one on the code and zero otherwise. The reality of the Ising ground state allows the bra and ket components in the folded tensor to be treated as the same real amplitude. Each of the $2n$ folded wavefunction components divided by $G_f$ equals $2^{L/2}\mathbb P_{f,L}$ from \eqref{eq:boundary-distribution}. Hence their product gives $2^{nL}$ times the independent probability weights. This converts the product of local code indicators into the product of Fourier characters with no extra factors. It proves \eqref{eq:code-correlations}. In particular at $\lambda=0$ each copy is uniformly distributed, only the zero word survives at each site, and $R_\alpha=1$, in agreement with \eqref{eq:Ralpha}.

\subsection{Gaussian pair amplitudes on the ring}

For the single-copy free-boundary distribution in \eqref{eq:boundary-distribution}, the two-spin amplitude at separation $r$ is
\begin{equation}
 K_L(r)=\left\langle s_j s_{j+r}\right\rangle_{f,L}
 =\frac{\langle\mathbf0|X_jX_{j+r}|\Omega_L\rangle}{G_f}.
 \label{eq:boundary-kernel}
\end{equation}
In the Gaussian Ising ground state, the intermediate-normalized two-spin component is the Bogoliubov pair amplitude, with Fourier symbol
\begin{equation}
 k(z)=\frac{\frac\lambda2(z-z^{-1})}{1-\frac\lambda2(z+z^{-1})+
 \sqrt{(1-\lambda z)(1-\lambda/z)}}=\sum_{r\in\mathbb Z} k_r z^r,
 \label{eq:pairing-symbol}
\end{equation}
where $z=e^{ik}$ on the unit circle, and the coefficients obey $k_{-r}=-k_r$. We choose the convention $k_r>0$ for $r>0$ in the paramagnetic phase. For $0<r<L$, the NS grid gives
\begin{align}
 K_L(r)&=\sum_{w\in\mathbb Z}(-1)^w k_{r+wL}\nonumber\\
 &=k_r+\sum_{w\geq1}(-1)^{w+1}(k_{wL-r}-k_{wL+r}).
 \label{eq:pairing-images}
\end{align}
The relative minus sign between the two images at each winding follows from the antisymmetry of the infinite-line kernel. In particular $K_L(r)=K_L(L-r)$ for these spin-pair amplitudes. The complementary path contributes with a positive sign, as used in appendix~\ref{app:winding-parity}.

\section{Magnetic boundary field theory}
\label{app:scattering}
\subsection{Critical-chain amplitude and magnetic scale}

The normalization in \eqref{eq:e8-mass-scale} uses the equal-time critical-chain correlation, not an adjustable metric factor. In the thermodynamic critical-chain solution \cite{Pfeuty:1970,Barouch:1971XY}, the order-parameter correlation $D_n=\langle X_jX_{j+n}\rangle$ at separation $n$ is a determinant of Majorana two-point functions. At criticality the entries, after a possible transpose, form the Cauchy matrix $1/[\pi(i-j+1/2)]$, $1\leq i,j\leq n$. The Cauchy determinant identity gives
\begin{equation}
 D_n=\left(\frac2\pi\right)^n\prod_{k=1}^{n-1}\left(1-\frac{1}{4k^2}\right)^{-(n-k)} .
\end{equation}
For example $D_1=2/\pi$, for Pauli matrices with eigenvalues $\pm1$ rather than spin operators with eigenvalues $\pm1/2$. Evaluating the product with the Barnes $G$-function (defined by $G(z+1)=\Gamma(z)G(z)$ and $G(1)=1$) gives the equivalent expression
\begin{equation}
 D_n=G(1/2)G(3/2)\frac{G(n+1)^2}{G(n+1/2)G(n+3/2)} .
\end{equation}
Using the large-argument expansion of $\ln G$ gives $D_n\sim G(1/2)G(3/2)n^{-1/4}$, and the half-integer identity for $G$ gives $A_\sigma=2^{1/12}e^{3\zeta'(-1)}$. This specifies the normalization of the lattice spin relative to the field in \eqref{eq:magnetic-action}. Dividing the lattice Hamiltonian perturbation by $v$ and replacing the site sum by $a_0^{-1}\int\dd y$ gives $h_\sigma=Jg\sqrt{A_\sigma}a_0^{-7/8}/v$, as used in the main text. Irrelevant operators and analytic mixing of lattice scaling fields can modify the finite-$g$ relation; the leading normalization does not remove these corrections.

\subsection{Minimal magnetic scattering data and TBA evaluation}

The bulk TBA determines the eight pseudoenergies $\varepsilon_a$,
\begin{align}
 \varepsilon_a(\theta;x)&=(m_a/m_1)x\cosh\theta-\sum_{b=1}^8\int_{\mathbb R}\dd\theta'\,
 \phi_{ab}(\theta-\theta')\,\mathcal L_b(\theta';x),\nonumber\\
 \mathcal L_a(\theta;x)&=\ln(1+e^{-\varepsilon_a(\theta;x)}),\qquad
 \phi_{ab}=-\frac{i}{2\pi}\partial_\theta\ln S_{ab} .
 \label{eq:magnetic-tba}
\end{align}
Here $S_{ab}$ is the diagonal bulk scattering amplitude. The operators on positive rapidities have kernels
\begin{equation}
 (\mathcal K_\pm)_{ab}(\theta,\theta')=
 [\phi_{ab}(\theta-\theta')\pm\phi_{ab}(\theta+\theta')]
 \frac{1}{1+e^{\varepsilon_b(\theta';x)}} .
\end{equation}

For reproduction of \eqref{eq:magnetic-tba}--\eqref{eq:integrable-g-formula} we use the block convention of \cite{Dorey:2006reflection}. Let $h_E=30$ and
\begin{align}
 (q)_\theta&=\frac{\sinh(\theta/2+i\pi q/(2h_E))}{\sinh(\theta/2-i\pi q/(2h_E))},\nonumber\\
 \langle q\rangle&=\left(\frac{q-1}{2}\right)_\theta\left(\frac{2h_E-q-1}{2}\right)_\theta^{-1},\qquad
 \langle\widetilde q\rangle=\left(\frac{q+1}{2}\right)_\theta\left(\frac{2h_E-q+1}{2}\right)_\theta^{-1}.
\end{align}
The minimal reflection factors are constructed as products of these blocks using the minimal solution of \cite{Dorey:2006reflection}.
For the elementary blocks,
\begin{equation}
 -i\partial_\theta\ln(q)_\theta=-\frac{\sin(\pi q/h_E)}{\cosh\theta-\cos(\pi q/h_E)},\qquad
 -i\partial_\theta\ln(q)_\theta|_0=-\cot(\pi q/(2h_E)),
\end{equation}
with zero derivative for constant blocks $q=0,h_E$. The bulk kernels may be generated from the $E_8$ incidence matrix $A$ in the mass ordering of table~\ref{tab:magnetic-masses}: $A_{ab}=1$ for edges $(1,3),(2,6),(3,5),(4,8),(5,7),(6,8),(7,8)$, symmetrically, and zero otherwise. Equivalently,
\begin{equation}
 A\boldsymbol m=2\cos\frac{\pi}{30}\,\boldsymbol m,\qquad
 \boldsymbol m=(m_1,\ldots,m_8)^{\mathsf T}.
 \label{eq:e8-mass-eigenvector}
\end{equation}
Define
\begin{equation}
 C_0=0,\qquad C_1=\mathbb I,\qquad C_{j+1}=AC_j-C_{j-1},\qquad C_{30}=0.
 \label{eq:e8-incidence-recurrence}
\end{equation} The bulk kernel is obtained from the elementary block derivatives with multiplicities $(C_{q-1}+C_{q+1})_{ab}$ for $1\le q\le29$, divided by $2\pi$. Constant blocks do not affect the kernels. The half-line TBA is discretized by the midpoint rule at spacing $0.035$ in rapidity, with maximum rapidity 12 and a cutoff in exponentially small occupations ($x\cosh\theta>45$). The determinant is evaluated using the symmetric kernel weighted on both sides by the square root of the TBA filling factor, with separate even and odd parity matrices. A spacing $0.025$ check at selected $x$ changes $\ln g_{\min}$ by less than $4\times10^{-10}$. The $x=0$ endpoint is set by CFT. These comparisons test discretization, not all systematic errors. The first occupation term of the determinant is $\tfrac12\sum_a\int_{\mathbb R}\dd\theta\,\phi_{aa}(2\theta)e^{-(m_a/m_1)x\cosh\theta}$, giving the cancellation used in \eqref{eq:fixed-ir}.

\paragraph{Threshold expansion.}
With $f_{\min,a}(y)$ the individual particle contribution in \eqref{eq:fixed-ir} at $y=m_a\ell$, the threshold expansion is
\begin{equation}
 f_{\min,a}(y)=e^{-y}\left[-\tfrac14+\frac{\kappa_{\min,a}}{\sqrt{8\pi y}}+O(y^{-3/2})\right],
 \qquad \kappa_{\min,a}=\delta'_{\min,a}(0).
 \label{eq:fixed-kappa}
\end{equation}
The full integrals retain the rapidity dependence of the reflection phase; higher connected orders start at the two-lightest-particle scale. Thus the eight terms are an expansion by particle content, not an ordered truncation with an error smaller than the eighth exponential. The coefficients in table~\ref{tab:magnetic-masses} show that all eight bulk masses occur in the minimal sector.

\begin{table}[tbp]
 \centering
 \begin{tabular}{c c r}
 \toprule
 $a$&$m_a/m_1$&$\kappa_{\min,a}$\\
 \midrule
 1&$1$&$-4.839580$\\
 2&$2\cos(\pi/5)$&$-15.965298$\\
 3&$2\cos(\pi/30)$&$-38.109372$\\
 4&$4\cos(\pi/5)\cos(7\pi/30)$&$-39.605291$\\
 5&$4\cos(\pi/5)\cos(2\pi/15)$&$-72.302544$\\
 6&$4\cos(\pi/5)\cos(\pi/30)$&$-82.618583$\\
 7&$8\cos^2(\pi/5)\cos(7\pi/30)$&$-116.498697$\\
 8&$8\cos^2(\pi/5)\cos(2\pi/15)$&$-180.872306$\\
 \bottomrule
 \end{tabular}
 \caption{Bulk $E_8$ masses in units of $m_1$ and minimal-boundary threshold reflection derivatives from the eight reflection amplitudes. These coefficients belong to the known minimal contribution, not to the physical free boundary.}
 \label{tab:magnetic-masses}
\end{table}

\subsection{Magnetic ultraviolet response}\label{app:magnetic-uv}

We derive the coefficients in \eqref{eq:fixed-physical-uv} and \eqref{eq:free-uv}, and their corresponding step coefficients. To derive their leading response, let $\Delta_\sigma=1/8$, $p=2-\Delta_\sigma=15/8$, and $C_\sigma=4.40490858\ldots$ so that $h_\sigma=(m_1/C_\sigma)^p$. At distance $t$ from the boundary, the normalized half-plane one-point function is $\langle\sigma(t)\rangle_B=A_B/(2t)^{\Delta_\sigma}$, with $A_+=2^{1/4}$, $A_f=0$ from the Ising Cardy boundary coefficients \cite{Cardy:1989boundary}. Mapping the semi-infinite cylinder to the unit disk by $z=\exp[-2\pi(t+is)/\ell]$, where $s$ is periodic and $t\geq0$, gives
\begin{equation}
 \langle\sigma(t,s)\rangle_{B,\ell}=A_B\left[\frac{\pi/\ell}{\sinh(2\pi t/\ell)}\right]^{\Delta_\sigma}.
 \label{eq:magnetic-uv-onepoint}
\end{equation}
The first derivative of the logarithm of the normalized ground-state overlap with respect to $h_\sigma$ at zero field is its integral over the semi-cylinder; the vacuum subtraction vanishes by spin-flip symmetry. The sign follows from the minus sign in \eqref{eq:magnetic-action}. The integral converges at both ends because $0<\Delta_\sigma<1$. The first-order contribution to the overlap logarithm before its extensive subtraction is $c_Bx^p$, with
\begin{equation}
 c_B=\frac{A_B\pi^{\Delta_\sigma-1}2^{\Delta_\sigma-2}}{C_\sigma^p}
 \operatorname{B}(\Delta_\sigma/2,1-\Delta_\sigma),
 \label{eq:magnetic-uv-coeff}
\end{equation}
where $\operatorname{B}$ is the beta function; the integral used is $\int_0^\infty(\sinh u)^{-\Delta}\dd u=2^{\Delta-1}\operatorname{B}(\Delta/2,1-\Delta)$. The free overlap is even under reversal of the bulk field, while the fixed overlap here is evaluated with its orientation held positive. The expansion at finite circumference is organized in powers of $h_\sigma\ell^p$ (cf. the boundary conformal perturbation analysis of \cite{Dorey:2000CPT,Dorey:2006reflection}). A term linear in $x$ may arise in the massive $g$-function from the extensive boundary energy; it cancels in $d_B$. Combining the first-order responses at circumferences $\ell$ and $2\ell$ gives the leading step coefficient in \eqref{eq:magnetic-fixed-uv}.

\paragraph{Free-boundary second-order response.}
For the free boundary the first derivative vanishes. In dimensionless cylinder coordinates $t,s\ge0$ (times in units of $\ell/(2\pi)$) and angular separation $\varphi$, the vacuum spin correlator is $C_0(t-s,\varphi)=[2\cosh(t-s)-2\cos\varphi]^{-1/8}$. The uniform free-boundary correlator, obtained by conformal mapping of the Ising half-plane two-point function \cite{Burkhardt:2021Mixed}, is
\begin{equation}
 C_f(t,s,\varphi)=C_0(t-s,\varphi)\frac{\sqrt{1-\sqrt{\xi}}}{(1-\xi)^{1/8}},\qquad
 \xi=\frac{\cosh(t-s)-\cos\varphi}{\cosh(t+s)-\cos\varphi}.
\end{equation}
Expansion of the normalized overlap \eqref{eq:magnetic-connected} to second order leaves the difference of the boundary and bulk connected correlators and the vacuum normalization across the time cut. Explicitly,
\begin{align}
 I_f&=\int_0^\infty\dd t\int_0^\infty\dd s\int_0^{2\pi}\dd\varphi\,[C_f(t,s,\varphi)-C_0(t-s,\varphi)],\nonumber\\
 I_0&=\int_0^\infty\dd t\,t\int_0^{2\pi}\dd\varphi\,C_0(t,\varphi),\nonumber\\
 c_f^{(2)}&=\frac{I_f-I_0}{2(2\pi)^{11/4} C_\sigma^{15/4}}.
\end{align}
The prefactor includes the two powers of the spin scaling field and the spatial translation integral. The integrals are convergent; the numerical quadrature uses separation $|t-s|\le240$ and minimum time $\min(t,s)\le40$ with Gauss--Legendre nodes in the separation, minimum time and angle, exploiting symmetry under $t\leftrightarrow s$ and angular reflection. Increasing the quadrature from 64 to 512 nodes per coordinate gives the estimate $c_f^{(2)}=-0.00564232345$ at the final resolution, and hence the step coefficient in \eqref{eq:magnetic-free-uv}. These are numerical quadrature estimates of the analytical integral, not exact decimal values.

For the aligned boundary, $c_+=0.11979151\ldots$ and
\begin{equation}
 d_+(x)=-\tfrac12\ln2+(2-2^p)c_+x^p+O(x^{2p}),\qquad
 (2-2^p)c_+=-0.19981418\ldots .
 \label{eq:magnetic-fixed-uv}
\end{equation}
A term linear in $x$ from the boundary energy subtraction cancels in $d_+$.

Therefore
\begin{equation}
 d_f(x)=(2-2^{2p})c_f^{(2)}x^{2p}+O(x^{4p})
 \simeq0.0646291\,x^{15/4}+O(x^{15/2}).
 \label{eq:magnetic-free-uv}
\end{equation}
The finite-ring coefficients of $x^{15/4}$ are $0.063374$ ($L=6$), $0.063676$ ($L=8$), and $0.063859$ ($L=10$). A linear $1/L$ extrapolation gives $0.064586$. These agree closely with the continuum integral.

\section{Numerical reconstruction and boundary spectrum}
\label{app:numerics}

\subsection{Thermal scaling-function reconstruction}
\label{app:thermal-continuum}\label{app:thermal-series-extension}\label{app:thermal-series40}

\paragraph{Complete Pauli moments.}
The complete Pauli moments of figure~\ref{fig:thermal-continuum} use the exact finite-ring Gaussian wavefunction. For a subset $S$ of occupied Jordan--Wigner sites, the intermediate-normalized even Gaussian vacuum has amplitudes $A_S=\operatorname{Pf}(K_S)$, where $\operatorname{Pf}$ denotes the Pfaffian and $K_S$ is the restriction to the occupied sites of the antisymmetric pairing matrix with upper-triangle elements $K_L(j-i)$ for $i<j$. We take $A_\varnothing=1$, and $A_S=0$ for odd $|S|$. Expansion of a Pfaffian along its first row expresses every even amplitude in terms of amplitudes of smaller subsets; this avoids repeated matrix factorizations. The normalized real spin amplitudes $\psi_S=A_S/\sqrt{\mathcal N}$ are obtained by summing $A_S^2$ over all even subsets; this norm is checked independently against \eqref{eq:bog-norm}. For a Pauli string with flip mask $u$ and longitudinal mask $v$ (identified with their subsets of sites), the expectation value up to a unit-modulus phase is
\begin{equation}
 B_{uv}=\sum_S(-1)^{|S\cap v|}\psi_S\psi_{S\triangle u},
\end{equation}
where $\triangle$ denotes symmetric difference. For each fixed $u$, a fast Walsh transform over $S$ computes all $B_{uv}$. Parity forces the expectations with odd $|u|$ to vanish; the remaining even subsets can be indexed by their first $L-1$ bits, with the last fixed by parity. On this subspace each longitudinal character occurs twice. Thus the exact normalized moment is $Q_\alpha=2^{-(L-1)}\sum_{u,v}'|B_{uv}|^{2\alpha}$, where the primed sums run over compressed even flip masks and the $2^{L-1}$ distinct longitudinal characters. Simultaneous rotations and spatial reversals of $u$ and $v$ preserve the distribution of expectation values. We therefore compute one Walsh transform for each dihedral orbit of $u$, multiplying the resulting sum by its exact orbit size. No Monte Carlo sampling or truncation of the Pauli sum is used. The full algorithm was checked using $Q_1=1$ and the independent norm product. Independent diagonalization of the full spin Hamiltonian followed by an uncompressed Walsh transform at seven sizes ($L=4,5,6,7,8,10,12$) reproduces all 35 entropy values to within $3\times10^{-14}$. Step scaling uses only pairs with data for both ring lengths at identical coupling.

As a separate exact check of \eqref{eq:leading-norm-windings} and \eqref{eq:leading-pauli-windings}, we compute formal wavefunction coefficients without the Bogoliubov transformation. Write $E_0/h=-L+e(\lambda)$ and $A_S(\lambda)=\langle S|\widetilde\Omega_L\rangle$ in the $Z$ basis, with $A_\varnothing=1$. If $\mathcal E$ denotes the set of bonds, a bond $b=\{j,j'\}$ flips its two endpoints and the Schr\"odinger equation gives
\begin{align}
 e(\lambda)&=-\lambda\sum_{b\in\mathcal E} A_b(\lambda),\\
 (2|S|-e(\lambda))A_S(\lambda)&=\lambda\sum_{b\in\mathcal E} A_{S\triangle b}(\lambda),\qquad S\ne\varnothing.
\end{align}
Order by order this recursion determines rational coefficients of all even-parity $A_S$. We form the polynomial series of $\mathcal N$ and $R_\alpha$ using the Walsh transform above with $\psi_S$ replaced by $A_S$, and take formal logarithms. For an even order $2n$, the open-chain subtraction is computed using the difference between sizes $n+1$ and $n$, as in \eqref{eq:open-coefficient-extraction}; at odd orders the bulk coefficients vanish. The two coefficients at orders $L$ and $L+2$ agree exactly with the analytical formulas for all nine combinations of $L=3,4,5$ and $\alpha=2,3,4$, giving 18 exact coefficient comparisons.

The direct reconstruction uses base lengths $L=5,6,7,8,9,10$ and their doubles. For nonzero flip mask $u$ the product $\psi_S\psi_{S\triangle u}$ is invariant under the flip; the Walsh transform may therefore be performed on the quotient by that flip, multiplying the nonvanishing transform coefficients by two. We evaluate 180 steps at 30 common values of $x$ ($0\leq x\leq24$). The complete moment check $Q_1=1$ has maximum absolute deviation $2.8\times10^{-14}$. This check is not an error bound on differences of small entropies in the far infrared. The direct curve uses only these complete Pauli sums, without a series or Monte Carlo truncation.

Thermal duality can be implemented in the even spin-parity subspace by interchanging the logical Pauli generators $Z_j$ and $X_jX_{j+1}$ (up to a one-site translation on the dual lattice). Both sets have the product constraint equal to unity in this sector, and the interchange preserves their commutation algebra. It therefore defines a Clifford map of the $L-1$ logical qubits and takes $H_L(\lambda)$ to $\lambda H_L(\lambda^{-1})$. Since the parity stabilizer supplies identical absolute Pauli moments for each logical operator and its stabilizer partner, the physical SRE in this subspace is invariant. Thus the finite-ring step is even in signed $x$; the one-sided thermodynamic subtraction may still introduce a term proportional to $|x|$ in the entropy itself. In the bosonic boundary representation below the projection of the energy vertex onto the common Neumann direction has boundary dimension $1/2$. Integrating the bulk-to-boundary behaviour $y^{-1/2}$ over a cutoff layer allows an $a_0^{1/2}$ correction. This motivates testing half powers of $1/L$, but does not prove that these powers alone describe all lattice corrections.

\paragraph{Connected coefficients and resummation.}

For even $L$, the connected-support and bond-parity selection rules of appendix~\ref{app:winding} give the expansion of the complete same-coupling step
\begin{equation}
 D_2(L,x)=\sum_{j=L/2}^\infty d_{2j}(L)e^{-2jx/L},\qquad
 d_{2j}(L)=[\lambda^{2j}]\{2M_2(L,\lambda)-M_2(2L,\lambda)\}.
 \label{eq:thermal-step-series}
\end{equation}

The same formal wavefunction recursion is used for rings of lengths $6,8,12,16$ through order 40. To compute the fourth moment, write $B_{uv}(\lambda)=\sum_S(-1)^{|S\cap v|}A_S(\lambda)A_{S\triangle u}(\lambda)$ in the compressed even-parity space. Then $R_2=2^{-(L-1)}\sum_{u,v}'B_{uv}^4$ and $\mathcal N=\sum_S A_S^2$. Products and logarithms are truncated in $\lambda$ at order 40. If $r_0=1$, the logarithm coefficients $c_n=[\lambda^n]\ln\sum_{k\geq0}r_k\lambda^k$ obey
\begin{equation}
 nc_n=nr_n-\sum_{j=1}^{n-1}jc_jr_{n-j}.
\end{equation}
The full coefficients follow from $M_2=4\ln\mathcal N-\ln R_2$. We reduce the flip masks by dihedral orbits, and use the minimum number of bond flips connecting the vacuum to a spin configuration to omit terms whose order exceeds 40. For $u\ne0$, the two configurations $S$ and $S\triangle u$ have equal amplitude products, so only the longitudinal characters even on $u$ contribute. These reductions preserve the full formal moment.

The recurrence, Walsh transforms and formal logarithms are evaluated modulo primes, using rational reconstruction after Chinese remaindering. The first seven primes suffice for reconstruction; all normalization, Pauli and full-SRE coefficients agree with a separate calculation modulo 998244353. The coefficients through order 36 for rings of 6, 8 and 12 sites also agree with the polynomial Walsh implementation without the orbit or flip-mask reductions. The first two step coefficients for each pair agree with twice \eqref{eq:leading-full-windings}.

For exact certification, note that the substitution $\lambda=4u$ makes the coefficients of the pairing symbol \eqref{eq:pairing-symbol} integral: the expansion of $\sqrt{1-4uz}$ has integer coefficients, with its nonconstant terms divisible by two. After rationalizing the symbol, the numerator is divisible by $2u(z-z^{-1})$ in the Laurent-polynomial series ring. The antiperiodic images and Pfaffian products preserve integrality. The character average in $R_2$ enforces a binary parity constraint and also preserves it. Thus the series of both $\mathcal N(4u)$ and $R_2(4u)$ have integer coefficients and constant term one, implying $n4^n d_n(L)\in\mathbb Z$. To bound these integers, take $|\lambda|=1/2048$ in the analytically continued Gaussian amplitudes. Each pair amplitude has modulus at most $|\lambda|$ (the denominator of the pairing symbol has modulus greater than one), so for rings of at most 16 sites the sum of absolute Pfaffian amplitudes is bounded by $\exp(120|\lambda|)$. The norm and the fourth Pauli moment are sums of products of two and eight amplitudes, respectively, and their nonconstant parts are bounded by $\exp(240|\lambda|)-1$ and $\exp(960|\lambda|)-1$. These bounds give $|M_2|<2$, and hence $|D_2|<6$, on the circle. Cauchy's coefficient bound then gives
\begin{equation}
 |n4^n d_n(L)|<6n\,8192^n\leq 240\,2^{520},\qquad 1\leq n\leq40.
\end{equation}
The reconstructed coefficients also agree modulo all eighteen primes obtained from $p_0=1000000007$ and the largest primes strictly below $p_0-1000i$, $i=1,\ldots,17$. Their product exceeds twice the bound, certifying the integers uniquely. All odd and lower powers vanish by the selection rule.
\paragraph{Perturbative coefficients.} The connected-support cancellation in \eqref{eq:thermal-step-split} eliminates the extensive linked-cluster contribution from the complete step, leaving the combination of finite-size corrections at the two ring lengths. For odd $L$, odd winding powers start at $L$, and even powers at $2L$; for even $L$ only even powers occur. We calculate the extended series by the spin-basis Schr\"odinger recursion above, without the Gaussian solution. Write $A_S=\sum_k A_{S,k}\lambda^k$ and $e=\sum_{k\geq1}e_k\lambda^k$. For $S\ne\varnothing$,
\begin{align*}
 e_k&=-\sum_{b\in\mathcal E}A_{b,k-1},\\
 A_{S,k}&=\frac{1}{2|S|}\left(\sum_{b\in\mathcal E} A_{S\triangle b,k-1}+\sum_{j=1}^k e_j A_{S,k-j}\right).
\end{align*}
The vacuum amplitude is one, and $A_{S,0}=0$ for nonempty $S$. We retain dihedral representatives of the even subsets. To obtain the Taylor coefficients of the physical entropy without explicitly multiplying large moment polynomials, we evaluate the truncated formal amplitudes at complex $\lambda$. The normalized fourth moment is continued holomorphically using bilinear products (no complex conjugation), and its logarithm is continued from the product-state branch. The coefficient extraction is a discrete Cauchy integral: for a ring of $N$ sites with entropy $M_2(N,\lambda)$,
\[
 [\lambda^k]M_2(N,\lambda)\simeq\frac{r^{-k}}{K}\sum_{j=0}^{K-1} M_2(N,re^{2\pi i j/K})e^{-2\pi i jk/K}.
\]
Conjugation symmetry, and evenness in $\lambda$ for even $N$, reduce the sampling. Subtracting the coefficients at $L$ and $2L$ with weights $2,-1$ gives $d_k(L)$; the forbidden powers are set to zero after checking them. This is numerical extraction of the same connected step coefficients, not a new exact rational enumeration of clusters.

We use formal wavefunction order 48 at radius $r=0.65$ (96 angular samples for odd rings, 48 for even rings except 40 for $N=10,20$, counted in the respective symmetry period). We repeat with order 56 at $r=0.70$ (72 for odd and 36 for even rings). Both extractions use the exact rational coefficients for $L=6,8$ through order 40. The largest absolute change in any retained or extracted coefficient through order 48 between the two runs is $1.57\times10^{-5}$. Before substituting the exact coefficients, the maximum absolute discrepancies through order 40 at $r=0.65$ are $2.44\times10^{-8}$ for $L=6$ and $3.66\times10^{-7}$ for $L=8$. The contour check measures extraction sensitivity, not a rigorous bound on the new coefficients.

\paragraph{Resummation.} Set $s=2$ for even $L$ and $s=1$ for odd $L$, and $z=\lambda^s=e^{-sx/L}$. We factor out $\lambda^L$ and approximate the Taylor series of
\[
 \frac{\lambda^{-L}D_2(L,x)-D_*-(L/s)D_*(1-z)}{(1-z)^2}
\]
by $P_m(z)/Q_n(z)$ with $Q_n(0)=1$. This gives
\begin{equation}
 D_2^{[m/n]}(L,x)=e^{-x}\left[D_*+\frac{L}{s}D_*(1-z)+(1-z)^2\frac{P_m(z)}{Q_n(z)}\right].
 \label{eq:thermal-pade-uv2}
\end{equation}
At $x=0$ this equals $D_*$ and its first derivative vanishes. The continuum critical value, not the actual finite-ring value, is imposed. The microscopic Taylor coefficients through the target order $N_{\rm ord}=L+s(m+n)$ are preserved. We use 75-digit arithmetic for the Pad\'e construction, $|m-n|\leq5$, and exclude denominators with a root within distance $0.025$ of $[0,1]$. At the target order we select the candidate minimizing its median RMS difference from the other admissible candidates at that order and the preceding two even truncation orders on the uniform grid of 601 points on $0\leq x\leq6$. No real-axis benchmark is used for this selection. The two radii give identical selected degrees at order 48.

The selected degrees for $L=5,\ldots,10$ are $[23/20]$, $[13/8]$, $[23/18]$, $[10/10]$, $[18/21]$ and $[10/9]$, respectively. On the available finite-ring benchmark points the RMS discrepancies are $0.0027$--$0.0054$ over $0\leq x\leq6$, including the imposed critical endpoint.

\paragraph{Continuum extrapolation.}
At each sampled $x$ we fit $D_2(L,x)$ by a polynomial of degree $k$ in $L^{-p}$, and take its intercept $A(x)$. The six direct fits, specified by $p,k$ and the sizes included, are listed in table~\ref{tab:thermal-cont-models}. The representative fit is quadratic in $L^{-1/2}$ using all six sizes. To impose the exact UV value smoothly, we use $A(x)+(D_*-A(0))e^{-x^2}$. The linear half-power fit gives the largest raw endpoint discrepancy ($-0.355467$ instead of $D_*$); it is included in the plotted spread. Near zero ($x<0.1$) we fit the corrected values through $x=0.15$ to an even polynomial through $x^6$ with constant $D_*$. From $0.1$ to 3 we use a cubic spline of the corrected data on $[0,3]$ with zero derivative at zero; for $3<x\leq24$ we use shape-preserving cubic interpolation of the logarithm of the positive corrected steps. Beyond 24 we continue the last two values with their numerical log slope. These choices do not impose either the CPT coefficient or the proposed infrared amplitude. They are numerical interpolation prescriptions, not a uniform continuum extrapolation theorem.

We evaluate \eqref{eq:thermal-dyadic-reconstruction} through 40 terms; the omitted sum is bounded by $2^{-40}$ times the supremum of the absolute continued step. For $x>0$ the numerical tail decays exponentially. The IR inset of the main figure ends at $x=12$; at $x=24$ the lattice coupling is already far from critical and the raw steps are of order $10^{-10}$. For example, the representative values of $e^x\Phi_2^{\rm th}(x)$ at $x=6,8,12,16$ are $1.282,1.405,1.627,1.794$. The raw finite-ring log slopes for $8\leq x\leq12$ range from $0.988$ to $0.995$; neither these fixed-size slopes nor the extrapolation prove the continuum rate or amplitude. No far-IR plateau is used as input.

For even base lengths, the leading full-SRE winding coefficient in \eqref{eq:leading-full-windings} gives
\[
 \lim_{x\to\infty} \frac{e^xD_2(L,x)}{2}=2(1-2C_L),\qquad C_L=4^{-L}\binom{2L}{L}.
\]
This tends to two when $L\to\infty$ is taken afterwards. It is not a proof of the amplitude in \eqref{eq:thermal-ir-conjecture}, which requires the continuum limit first. 

If the reconstructed function possesses a regular one-sided derivative at zero, integrating the step identity gives
\begin{equation}
 b_2=\frac{1}{2\ln2}\int_0^\infty \frac{\mathcal D_2(y)-D_*}{y^2}\,\dd y.
\end{equation}
For a generic numerical step, this expression measures the average of the small-$x$ slope over a dyadic logarithmic interval; it need not establish the existence of an exact derivative (the dyadic equation alone permits small logarithmically periodic modulation). For the representative numerical reconstruction the difference quotient at $10^{-4}\leq x\leq2\times10^{-4}$ varies from $1.23996$ to $1.24009$. Across the six models the slope estimates range from approximately 1.08 to 1.24. We therefore quote a numerical one-sided slope, not an exact coefficient. The exact half-index slope, in contrast, is $1/2$.

\paragraph{Continuum reconstruction.} We use the same polynomial extrapolation in $L^{-p}$ as for the direct calculation (table~\ref{tab:thermal-cont-models}), now applied to the rational functions \eqref{eq:thermal-pade-uv2}. For the representative quadratic fit in $L^{-1/2}$ the intercept is the linear combination of the six resummed functions with weights $(16.15661,-11.92940,-16.70685,-9.70213,3.43744,19.74434)$, in increasing order of $L$. These weights sum to one; hence the UV constraints are inherited without an additional endpoint correction. The weights can amplify small resummation errors. The continuum step is inserted in \eqref{eq:thermal-dyadic-reconstruction} with 40 terms, without interpolating the resummed functions or introducing an infrared tail fit. The change in the preferred $\Phi_2$ between the two radius/order extraction runs is at most $1.01\times10^{-5}$ on $[0,6]$.

For the representative extrapolation, the RMS difference from the direct reconstruction decreases from $0.02516$ at order 40 to $0.00387$ at order 48, on $[0,6]$; on $[1,6]$ the corresponding values are $0.00356$ and $0.00107$. Both reconstructions use the same extrapolation model, so this is a test of the perturbative resummation, not a controlled continuum error estimate. Table~\ref{tab:thermal-cont-models} shows the sensitivity of the order-48 reconstruction to the extrapolation. In particular, the larger weights of the quadratic fit to the four largest sizes can amplify errors in the ultraviolet. Although the positive maximum is robust, its location, the zero crossing and especially the UV curvature vary with the fit; the Pad\'e extrapolation does not independently fix $c_2$. The leading winding power is retained by construction; its fixed-size amplitude and subsequent size extrapolation do not prove the conjecture \eqref{eq:thermal-ir-conjecture}.

\begin{table}[tbp]
\centering\small
\setlength{\tabcolsep}{4pt}
\begin{tabular}{ccc|rr|rrrr}
\toprule
 & & & \multicolumn{2}{c|}{Direct} & \multicolumn{4}{c}{Series + Pad\'e}\\
$p$ & $k$ & Sizes & $x_{\max}$ & $\Phi_{\max}$ & $x_{\rm zero}$ & $x_{\max}$ & $\Phi_{\max}$ & Curvature\\
\midrule
$1/2$ & 2 & 5--10 & 1.119 & 0.1673 & 0.385 & 1.161 & 0.1633 & 5.36\\
$1/2$ & 2 & 7--10 & 1.122 & 0.1668 & 0.748 & 1.364 & 0.1476 & $-23.08$\\
1 & 1 & 7--10 & 1.230 & 0.1463 & 0.447 & 1.233 & 0.1461 & 1.65\\
1 & 2 & 7--10 & 1.201 & 0.1511 & 0.563 & 1.283 & 0.1459 & $-4.56$\\
1 & 2 & 5--10 & 1.208 & 0.1499 & 0.429 & 1.216 & 0.1493 & 2.80\\
$1/2$ & 1 & 5--10 & 1.152 & 0.1842 & 0.377 & 1.156 & 0.1832 & 1.98\\
$1/2$ & 2 & 5--9 & -- & -- & 0.213 & 1.019 & 0.1728 & 14.38\\
\bottomrule
\end{tabular}
\caption{Sensitivity to polynomial fits of degree $k$ in $L^{-p}$. All six direct fits enter the shaded band in figure~\ref{fig:thermal-continuum}; the last row tests omission of the largest pair in the series reconstruction. Curvature is the series step's quadratic coefficient estimated at $x=10^{-4}$, not a continuum prediction.}
\label{tab:thermal-cont-models}
\end{table}
\FloatBarrier

\subsection{Candidate thermal ultraviolet curvature from boundary CPT}
\label{app:thermal-cpt}

We use the critical replica boundary of \cite{Hoshino:2025CFT} (their eqs.~(57), (61), (62), (120)). In the bosonized description eight Ising energy fields form four pair sums $E_i=2\cos(2\phi_i)$, with normalization $\langle E_i(z)E_i(0)\rangle=2/|z|^2$. The overall sign of the mass perturbation is immaterial at second order. The common Neumann direction of the four bosons and their relative Dirichlet directions give the image matrix $J/2-I$, with $J$ the all-ones matrix. The reference boundary sews them pairwise, giving a permutation image matrix with zero diagonal. The common zero mode is integrated, so a single energy vertex has zero one-point function. In this calculation we use the invariant untwisted energy vertices: the sign-image copies in the orbifold sum have equal normalized correlators, and propagation from the vacuum with untwisted insertions does not connect to a twisted-sector boundary component. This is the sector prescription used for the candidate curvature; a full independent check of the continuum replica boundary and mass normalization is still needed before treating it as exact.

Write $t,s\geq0$ for Euclidean times in units $\ell/(2\pi)$ and $\varphi$ for the angular separation. Set $U=4\sinh t\sinh s$, $B=2\cosh(t+s)-2\cos\varphi$, and $A=B-U$. The diagonal vertex correlator difference is $2A^{-1}(\sqrt{B/U}-1)=2/[\sqrt U(\sqrt B+\sqrt U)]$. Each of the twelve ordered distinct pairs at the replica boundary contributes $2/\sqrt{UB}$, while the reference has four ordered sewn pairs contributing $2/B$. Thus the difference for the sum of all energy fields in the two boundary overlaps is
\begin{equation}
 \mathcal C(t,s,\varphi)=8\left[\frac{1}{\sqrt U(\sqrt B+\sqrt U)}+\frac{3}{\sqrt{UB}}-\frac{1}{B}\right].
\end{equation}
The bulk coincident-point singularity cancels in the diagonal difference. With the perturbation $m/(2\pi)$, the two cylinder area measures, the scaling dimension one of the energy field and the integral over the common angle give $-x^2/(16\pi^3)$ multiplying the integrated correlation difference in $\Phi_2$. Taking the step changes this coefficient by a factor $-2$. Therefore
\begin{equation}
 c_2=\frac{1}{8\pi^3}\int_0^\infty\dd t\int_0^\infty\dd s\int_0^{2\pi}\dd\varphi\,\mathcal C(t,s,\varphi).
\end{equation}
For numerical evaluation the integral of $1/\sqrt{UB}$ is
\begin{equation*}
 \frac{\pi^3}{2}\,{}_4F_3\!\left(\tfrac12,\tfrac12,\tfrac12,\tfrac12;1,1,1;1\right),
\end{equation*}
while the integral of $1/B$ is $\pi^3/4$. The diagonal difference is regularized by the algebraic cancellation above. Transforming $e^{-t}=\sin a$, $e^{-s}=\sin b$ reduces it to a convergent integral on $[0,\pi/2]^2\times[0,2\pi]$ with integrand
\begin{equation*}
 \left[\sqrt{(1-\sin a\sin b)^2+4\sin a\sin b\sin^2(\varphi/2)}+\cos a\cos b\right]^{-1}.
\end{equation*}
A Gauss--Legendre rule with orders 128, 256 and 512 gives $c_2=1.832613679$, $1.832613678$ and $1.832613678$, respectively. The uncertainty in interpreting this number comes from the boundary CFT prescription, not the quadrature. Fitting the direct steps minus their value at zero to an even polynomial in $x$ through $x^6$ on $0<x\leq0.15$ gives finite-ring curvature estimates rising from about $1.05$ at $L=6$ to $1.20$ at $L=10$; extrapolating them quadratically in $L^{-1/2}$ gives about $1.82$. The candidate CPT value is not used in the continuum interpolation or its extrapolation band.

\FloatBarrier

\subsection{Magnetic scaling-function reconstruction}
\label{subsec:magnetic-numerics}

For the fixed boundary, $D_+(L,x)$ and $d_+(x)$ are given by \eqref{eq:half-step} on the magnetic trajectory of \eqref{eq:magnetic-free-step}; the integrable prediction is $2\ln g_{\min}(x)-\ln g_{\min}(2x)$.

In parallel with the thermal calculation, we expand the logarithms of the overlaps, now around the critical chain at $g=0$. One way to see the connected nature of the expansion is to write $Z_{BB}(T,g)=\langle B|e^{-TH_L(g)}|B\rangle$. For a nondegenerate ground state with positive overlap,
\begin{equation}
 \ln G_B(L,g)=\lim_{T\to\infty}\left[\ln Z_{BB}(T,g)-\tfrac12\ln Z_{BB}(2T,g)\right].
 \label{eq:magnetic-connected}
\end{equation}
Derivatives of $\ln Z_{BB}$ generate connected imaginary-time correlation functions of the longitudinal perturbation. Unlike the thermal expansion about a product state, critical correlations extend over the entire ring; the simple thermal finite-interval support rule does not apply. We compute the Taylor coefficients by a projected-resolvent recursion for the ground-state vector, obtaining the fixed-overlap step series
\begin{equation}
 D_+(L,x)=\sum_{n=0}^{40}b_n(L)u^n+O(u^{41}),\qquad u=x^{15/8},
 \label{eq:fixed-series}
\end{equation}
for base lengths $L=6,8$. 
With the same recursion as for the fixed overlap, we compute
\begin{equation}
 D_f(L,x)=\sum_{n=0}^{20}a_n(L)w^n+O(w^{21}),\qquad w=x^{15/4},
 \label{eq:free-series}
\end{equation}
for $L=6,8,10$. This is the longitudinal-field expansion through order 40. 

\paragraph{Connected coefficients and direct overlaps.} We use the translation-invariant orbit basis in the $X$ eigenbasis of \eqref{eq:magnetic-H}, with each orbit normalized by the square root of its size. Positivity and uniqueness place the ground state in this sector. If $s_i$ is the size of orbit $i$, and $w_i$ the normalized ground-state components, then $G_+=w_{\rm all\,up}$ and $G_f=2^{-L/2}\sum_i\sqrt{s_i}w_i$. For the step expansion at base length $L$, write $H_N=H_N(0)+uV_N$ on both $N=L,2L$, where $u=x^{15/8}$ and $V_N=-J(2/(c_mL))^{15/8}\sum_j X_j$. In intermediate normalization let $\psi(u)=\sum_{n\geq0}\psi_nu^n$, $E(u)=\sum_{n\geq0}E_nu^n$, with $\langle\psi_0|\psi_n\rangle=0$ for $n>0$. The recursion is
\begin{align}
 E_n&=\langle\psi_0|V_N|\psi_{n-1}\rangle,\nonumber\\
 (H_N(0)-E_0)\psi_n&=-V_N\psi_{n-1}+\sum_{k=1}^n E_k\psi_{n-k}.
\end{align}
The singular system is solved on the orthogonal complement of $\psi_0$, by a reduced sparse LU solve for $N\leq16$ and a projected iterative solve for the free-overlap series at $N=20$. We form the scalar series $\ln\langle B|\psi(u)\rangle-\tfrac12\ln\langle\psi(u)|\psi(u)\rangle$ and then the step $2\ln G_B(L)-\ln G_B(2L)$ at the common field. The coefficients of \eqref{eq:fixed-series} and \eqref{eq:free-series} are evaluated in floating-point arithmetic; the vanishing odd free coefficients provide a symmetry check. For Pad\'e $[m/n]$ in $u$ (fixed) or $w=u^2$ (free), the numerator and denominator are matched through degree $m+n$ with denominator constant one. The separate direct eigensolver uses the same Hamiltonian at finite $g$ without truncating the Taylor series. Residual norms over the displayed crossover datasets are below $5.0\times10^{-12}J$. The additional $(11,22)$ free steps in the infrared have residuals below $4\times10^{-13}J$. These are solver diagnostics, not bounds on the series or continuum errors.

\paragraph{Fixed-boundary identification.} Linear $1/L$ extrapolation of the direct fixed steps for $L=6,8,10$ gives RMS and maximum absolute discrepancies from the minimal prediction of $4.48\times10^{-4}$ and $1.07\times10^{-3}$, respectively, across 27 nodes on $0\leq x\leq10$, without fitting the mass scale. The $[9/13]$ fixed-boundary approximants in $u$ (field order 22), selected with reference to the direct benchmark, also reproduce the finite-ring steps, with RMS deviations $1.87\times10^{-4}$ and $1.98\times10^{-4}$ at $L=6,8$. This supports, but does not prove, the identification.

\paragraph{Series-only selection and reconstruction.}
For the free-boundary resummation we consider $[n-1/n]$ approximants, $3\le n\le10$, in $w=x^{15/4}$. Denominator roots with positive real part and $|\operatorname{Im}w|<0.05\operatorname{Re}w$ are excluded. For consecutive admissible degrees at all three base lengths, we minimize the maximum over lengths of the RMS difference between the two approximants on 801 uniformly spaced points in $0\le x\le8$. The minimum score is $7.89\times10^{-5}$ at $n=6$, selecting $[5/6]$ without the direct data. This uses coefficients through $w^{11}$ (field order 22), not all the available coefficients through field order 40. Extrapolating the rational steps linearly in $1/L$ and applying \eqref{eq:free-dyadic} gives the dashed curve of figure~\ref{fig:magnetic-crossover}. The extrapolated critical free step is $1.58\times10^{-4}$ rather than exactly zero; no adjustment is imposed in this curve. The adjacent Pad\'e degree and quadratic size fit give maxima $0.04514$ and $0.04603$, respectively, compared with $0.04494$ for the representative series fit. The large-$x$ algebraic decay of the rational functions is not a physical infrared prediction.

\paragraph{Direct continuum reconstruction.}
At $x\le3.5$ we use base lengths $6,8,10$ and linear $1/L$ extrapolation, with quadratic fits as a sensitivity check. For $0\le x\le0.75$ we extrapolate the even free Taylor coefficients and set the constant and first nonzero coefficient to $0$ and $0.0646291$, respectively, using the CFT result. A shape-preserving cubic interpolant joins the series at $0.75$ to the remaining common nodes. At $x=4,6,8,10,12,14,16,20,24$ the direct data cover six base lengths $L=6,8,9,10,11,12$. The preferred continuation above $x=3.5$ uses quadratic fits of $\ln D_f$ against $1/L$ at each node, followed by shape-preserving interpolation of the resulting logarithms, matched to the low-$x$ step at $3.5$. We use 30 terms of \eqref{eq:free-dyadic}; beyond $x=24$ the last measured extrapolated logarithmic slope sets the continuation. Replacing it by zero changes the preferred full entropy by at most $1.26\times10^{-9}$ over the plotted grid $0\le x\le12$. Neither the conjectured mass nor its amplitude enters this prescription. The sensitivity band uses log-linear, log-quadratic and raw-quadratic fits with all six lengths or $L\ge8$, and the two low-$x$ extrapolations. Raw-linear fits are excluded in the IR because their intercept becomes negative at $x=20,24$. The band is not a confidence interval. Large $x$ at fixed $L$ need not be in the scaling regime.

For a held-out-size check, quadratic fits of $\ln D_f$ excluding $L=12$ predict the $L=12$ values to within $0.060\%$ at the nodes $4\le x\le12$. This is a finite-size prediction test, not an error estimate for the continuum intercept. The UV estimate of $b_M$ uses the small-$x$ TBA slope after subtraction of the known $x^{15/8}$ term (approximately $-0.03010$ in $\ln g_{\min}$) and the reconstructed free slope (approximately $0.074$). The latter varies with dyadic phase; a regular derivative is assumed in quoting $b_M\simeq0.088$. 

\subsection{Localized magnetic boundary spectrum}\label{app:magnetic-spectrum}
\paragraph{Unconstrained overlap decay.} Fitting a straight line in $x$ to the logarithm of the extrapolated free-boundary steps at $x=8,10,12$ gives decay rates $0.81757$ and $0.80464$ for linear and quadratic size extrapolations of $\ln D_f$, respectively, using all six base lengths. For an isolated nondegenerate level of rate $r$, $e^{rx}d_f(x)/2$ tends to one. The quadratic size fit gives $0.907,0.922,0.923$ at these nodes for $r=\cos(\pi/5)$, against $0.077,0.042,0.023$ for $r=1/2$. These tests use no continuation beyond the measured nodes and do not determine the exact asymptotic amplitude.

\paragraph{Physical strip.} The large open intervals use two-site DMRG \cite{White:1992DMRG,Schollwoeck:2011MPS} with real matrix product states of bond dimension $\chi$.\par The $n$th state is optimized with the penalty $4J\sum_{k<n}|\psi_k\rangle\langle\psi_k|$; its energy uses the physical Hamiltonian. In the physical free/free strip the two lowest gaps approach a common subgap scale, whereas the next gap approaches the bulk threshold. At $g=0.02$, length 60, the first three gap ratios in units of $v m_1^{\rm sc}$ are $(0.807332,\allowbreak 0.807457,\allowbreak 1.010629)$. The end-to-end splitting is consistent with the evanescent wave number $\sqrt{m_1^2-\epsilon_b^2}$: unconstrained exponential fits of the splitting in $Na_0m_1^{\rm sc}$ to the three longest intervals at $g=0.04,0.02,0.01$ give slopes $0.59296,0.59074,0.58947$, compared with $0.59183,0.59001,0.58902$ from the respective measured mean gaps. This supports localization under the lightest-particle tail hypothesis \cite{Bajnok:2005BoundaryFiniteSize}. In the free/pinned geometry (pinning term $-2JX_N$) the localized excitation is isolated at one end. The longest free/pinned intervals at $(g,N)=(0.000625,300)$ and at $(0.0003125,400)$ give normalized gaps $0.808932$ and $0.809000$ at bond dimensions 40 and 28. At the former field and length, increasing $\chi$ from 24 to 40 changes the gap ratio by less than $2\times10^{-6}$. Fits to the weakest four to six fields with corrections $g^s$ (free or fixed $s$) or $g^{11/15}$ and $g^{16/15}$ give intercepts approximately $0.80894$--$0.80924$ when the weakest point is included; this spread is not a confidence interval. No additional subgap level is resolved: at $g=0.01$ the next gap for free/pinned lengths 94, 164 and 234 approaches the periodic gap proxy from above, with ratios $1.01240$, $1.00360$ and $1.00166$. The checks are finite-field evidence for a single subgap level, not a proof.

For the independent dilute $A_3$ check we use the diagonal boundary weights of \cite{Batchelor:1996boundary}, crossing parameter $5\pi/16$ and boundary parameter $-\lambda/2$, with fixed outer/central heights $(1,2)$. The Hamiltonian is $-\tfrac12\partial_u\ln\mathbb T(u)|_{u=0}$ up to scalar terms, where $\mathbb T$ is the double-row transfer matrix. The exact bulk ratio of \cite{Batchelor:1998Masses} is
\begin{equation}
 \rho_a(u;q)=\prod_{k\in\mathcal A_a}
 \frac{\vartheta_4(k\pi/60-8u/15,q)\vartheta_3(k\pi/60+8u/15,q)}
 {\vartheta_3(k\pi/60-8u/15,q)\vartheta_4(k\pi/60+8u/15,q)},
\end{equation}
with $\mathcal A_1=\{1,11\}$, $\mathcal A_2=\{7,13\}$, and $q$ is the lattice nome raised to the power $8/15$. The shifts $u\mapsto u\pm3\pi/16$ send the block labels to $-5,7,5,17$; inverse blocks cancel and $17$ is equivalent to $13$. This gives the bulk fusion identity used in the main text. At lattice nome $0.1$, width 12, the five tested spectral parameters $u=0.1,0.3,0.6,1.0,1.4$ give absolute differences between the localized excited/ground double-row eigenvalue ratio and $\rho_2$ below $3.0\times10^{-12}$, with relative eigenvector residuals below $1.1\times10^{-13}$. At lattice nome $0.04$ and strip width 14 the gap divided by the exact lightest lattice mass is $0.808958220$, versus $M_2/(2M_1)=0.808958140$. The boundary relation is a numerical thermodynamic-limit conjecture, not a consequence of the bulk theta identity. At criticality the central/central Hamiltonian spectrum agrees at the tested widths with the union of the outer/equal and outer/opposite spectra, consistent with $\chi_{\mathbb1}+\chi_\varepsilon$ for the free Cardy boundary. We use these data only to motivate the infrared scale in the SRE; no free reflection factor or exact free $g$-function is inferred from them.

\subsection{Numerical R\'enyi-index dependence of the magnetic infrared scale}
\label{app:renyi-ir-numerics}

We evaluate complete Pauli sums from normalized real ground states of \eqref{eq:magnetic-H}, with translation and reflection symmetry and Walsh transforms of the products of wave-function amplitudes. In a binary configuration basis the magnitude of the expectation of the string labelled by bit flips $u$ and phases $v$ is $|\sum_s(-1)^{v\cdot s}\Omega(s)\Omega(s\oplus u)|$. All contributing strings are included, without a sampling approximation. Odd-$Y$ strings vanish by reality. The Shannon limit and \eqref{eq:half-derivative} are accumulated directly, treating $a^q\ln a$ as zero at $a=0$. The half-index overlap identity and $Q_1=1$ provide checks on the full moment. The maximum ground-state residual in the main index scan is $8.42\times10^{-13}$; the purity and half-index step discrepancies are below $4.6\times10^{-14}$ and $1.8\times10^{-13}$, respectively. These do not certify every small Pauli expectation. Comparing numerical cutoffs $10^{-14}$ and $10^{-12}$ gives a maximum difference of about $5.6\times10^{-5}$ for the $\alpha=1/4$ steps in the main scan, so very small-index results require particular caution. The corresponding maximal change of the derivative step is $3.62\times10^{-8}$.

The main scan comprises 1440 steps at 30 indices from $1/4$ to 4, with common base lengths $L=5,\ldots,9$ and $x=4,6,\ldots,20$; a subset of 15 indices extends to $L=10$ for $x\leq14$. The extended dataset includes 24 further steps on the $(10,20)$ pair, at eight indices and $x=16,18,20$. For these large-ring steps the maximum residual is $8.75\times10^{-13}$, the purity discrepancy is below $2.4\times10^{-14}$, and the half-index step check differs by at most $2.6\times10^{-12}$. The cutoff change reaches $1.61\times10^{-4}$ at $\alpha=1/4$. All use the leading continuum mass normalization \eqref{eq:e8-mass-scale}. Rates are endpoint slopes \eqref{eq:general-effective-rate}; windows with a sampled sign change or a zero are excluded. Both the direct step and the subtracted step are evaluated wherever defined. The alternative-cutoff rates use the alternate cutoff for $D_\alpha$ and the baseline values for $D_{1/2}$ and $D_2$; this probes cutoff sensitivity of the index-dependent Pauli sum.

The reference $r_2^{\rm ref}=1.009483$ comes from the quadratic $1/L$ extrapolation of the second-index log step over $8\leq x\leq12$ using the dedicated second-index calculation, which extends to $L=10$. Its range over linear and quadratic fits in $1/L$, $1/L^2$ and $1/\sqrt L$ is $[0.93662,1.08172]$. This is a common calibration uncertainty for all generic rates in \eqref{eq:aligned-rate}, shown only once in figure~\ref{fig:renyi-ir}. The half-index diamond is not calibrated in this way: it is obtained from the free-boundary log steps at $x=8,10,12$, using base lengths $6,8,9,10,11,12$. The quadratic and linear $1/L$ fits give $0.804638$ and $0.817566$, respectively. It measures the decay of the free-boundary contribution, not directly the full entropy or the physical strip gap.

\paragraph{Comparison of estimators.} Table~\ref{tab:renyi-rate-methods} compares the two estimators on the same ring pair and with the same reference. It also shows the quadratic $1/L$ intercepts of the aligned rates, using all available sizes with valid windows and a common sign. No conjectured rate is imposed. Below half index subtraction mitigates competition near the exceptional point, but extrapolation of either estimator is sensitive to size corrections: for instance the subtracted intercepts at $1/4$ and $3/8$ differ appreciably from the largest-ring values. Just above half index, the derivative prediction \eqref{eq:derivative-channel-test} provides a separate criterion. On $L=9$ and $12\leq x\leq20$, we retain the contiguous range above half index for which the ratio of the two sides is at least $0.75$ and its maximum-to-minimum ratio is at most $1.10$. These practical tolerances select $\alpha\leq0.6$ (the minimum ratio is $0.754$ at $0.6$, but $0.634$ at $0.625$). At $0.7$ the subtracted step changes sign within $12\leq x\leq20$ for $L=9$, and at larger indices the subtraction progressively approaches $-D_{1/2}$. Thus its inferred rate above one reflects the artificially introduced half-index term, not the generic infrared channel. Unconstrained two-channel fits do not stably separate the competing exponents in the intermediate regime.

\begin{table}[!htbp]
 \centering
 \small
 \begin{tabular}{c|cc|cc}
 \hline
 & \multicolumn{2}{c|}{$L=9$} & \multicolumn{2}{c}{Quadratic $1/L$ intercept}\\
 $\alpha$ & Direct & Subtracted & Direct & Subtracted\\ \hline
0.25 & 0.258 & 0.258 & 0.159 & 0.159 \\
0.375 & 0.379 & 0.383 & 0.292 & 0.294 \\
0.475 & 0.351 & 0.479 & -1.178 & 0.405 \\
0.5 & 0.761 & -- & 0.827 & -- \\
0.525 & 0.625 & 0.524 & 0.508 & 0.460 \\
0.6 & 0.668 & 0.586 & 0.582 & 0.539 \\
0.625 & 0.692 & 0.604 & 0.615 & 0.635 \\
0.65 & 0.718 & 0.620 & 0.647 & -- \\
0.7 & 0.769 & 0.665 & 0.713 & 0.786 \\
0.75 & 0.819 & 0.679 & 0.777 & 0.726 \\
0.875 & 0.917 & 0.715 & 0.904 & 0.764 \\
1 & 0.969 & 0.733 & 0.968 & 0.787 \\
1.5 & 1.005 & 0.749 & 1.005 & 0.811 \\
2 & 1.009 & 0.752 & 1.009 & 0.815 \\
4 & 1.010 & 0.755 & 1.010 & 0.818 \\
 \hline
 \end{tabular}
 \caption{Comparison of reference-aligned endpoint rates \eqref{eq:aligned-rate} over $16\leq x\leq20$, at the baseline cutoff. The last two columns use base lengths $5$--$9$ or $5$--$10$ where available, omitting sign-changing windows (at $\alpha=0.475$, $L=5$ is excluded for the direct estimator). A dash denotes an identically zero subtracted step at half index or the absence of a common sign across sizes (at $0.65$). The negative intercept illustrates the instability of a direct single-rate extrapolation near a cancellation. These are comparison estimates, not uniform-precision continuum rates.}
 \label{tab:renyi-rate-methods}
\end{table}

For the triangles in figure~\ref{fig:renyi-ir} we retain the largest available ring at each index ($L=9$ or 10) and the window $16\leq x\leq20$. Their bars span the available sizes $L=8,9,10$, the windows $12\leq x\leq20$ and $16\leq x\leq20$, and the available cutoffs. For the circles we extrapolate the relative rates $R[D_\alpha]-R[D_2]$ in quadratic $1/L$, using all available base lengths, and add the reference. Their bars include the full envelope of the six linear and quadratic size prescriptions in $1/L$, $1/L^2$ or $1/\sqrt L$, both windows and the available cutoffs. The quadratic $1/L$ prescription has the smallest pooled held-out-size RMS error, $8.9\times10^{-5}$, for the intermediate indices $0.625,0.75,0.875$ with $L=10$ data in the two windows. This tests prediction of a larger finite ring, not convergence of the intercept. As a further check, direct absolute-rate fits in the original far-infrared scan give a six-prescription range $0.860$--$1.238$ at index two. In particular, the comparatively small bars of the reference-aligned rates above one reflect correlated corrections, not a comparably small uncertainty of their absolute continuum exponents. The field at $x=20$ is still $g\simeq0.57$ for $L=10$; these sensitivity ranges do not bound continuum or finite-window errors.

\paragraph{Derivative test.} The derivative test uses five ring pairs, $L=5,\ldots,9$, at seven values $x=8,10,\ldots,20$. The derivative step is positive at all these nodes, with $\max|Q_1-1|<6.3\times10^{-15}$ and half-index identity errors below $1.8\times10^{-14}$. Normalizing each step to its value at $x=8$ and compensating by $e^{(x-8)/2}$ gives values at $x=20$ between $1.460$ and $1.585$ for the derivative and between $0.062$ and $0.155$ for the half-index step. A free fit of the continuum derivative step to $C x^p e^{-rx}$ on $12\leq x\leq20$ gives $(r,p)=(0.484,0.639)$ for the quadratic $1/L$ prescription, $(0.498,0.457)$ and $(0.495,0.509)$ for linear and quadratic $1/L^2$, respectively. The linear $1/L$ fit gives $(0.597,1.709)$; the half-power fits give rates $0.795$ and $0.150$. The slow derivative channel is apparent in the full normalized finite-ring data, but its precise continuum exponent is not resolved by these fits.



\end{document}